\documentclass[numberwithinsect,a4paper,USenglish,cleveref,autoref,thm-restate]{lipics-v2021}

\pdfoutput=1 
\hideLIPIcs  
\makeatletter
\AtBeginDocument{\let\@oddfoot\@empty}
\makeatother

\usepackage{graphicx}
\usepackage{float}
\graphicspath{{pictures/}}
\usepackage{algpseudocode}
\usepackage{amsthm}
\usepackage{caption}
\usepackage{todonotes}
\nolinenumbers

\definecolor{cadmiumgreen}{rgb}{0.0, 0.42, 0.24}

\reversemarginpar
\usetikzlibrary{
    arrows.meta,
    positioning,
    fit,
    backgrounds
}
\usepackage{xcolor}
\usetikzlibrary{shapes.geometric,positioning,fit,backgrounds,arrows.meta,calc}
\definecolor{myyellow}{RGB}{230, 218, 122}
\definecolor{myorange}{RGB}{237, 154, 111}
\definecolor{mygreen}{RGB}{24,92,33}
\definecolor{myblue}{RGB}{100, 164, 222}
\definecolor{mypurple}{RGB}{146,39,143}
\definecolor{mypink}{RGB}{232, 135, 193}
\definecolor{myline}{RGB}{34,86,106}

\newcommand{\insect}[1]{\bigcap{#1}}
\newcommand{\Supp}{\mathsf{Supp}}
\newcommand{\Int}{\mathsf{Int}}
\newcommand{\half}{\mathrel{\rightharpoonup}}
\newcommand{\ip}{\mathcal{I}}
\newcommand{\op}{\mathcal{O}}

\NewDocumentCommand{\outh}{ o o }{%
  \IfValueT{#1}{%
    \IfValueT{#2}{%
      o(#1\ensuremath{\rightharpoonup}#2)%
    }%
  }%
}

\title{Distributed Color Reduction Beyond Iterated One-Round Algorithms} 

\author{Kritika Kashyap\footnote{Kritika Kashyap is the lead
author of this work. The remaining authors are listed in
alphabetical order.}}
{Institute of Algorithms and Theory, Graz University of Technology, Austria \and \url{https://www.tugraz.at/institute/atcs/people/kritika-kashyap}}
{kritika.kashyap@tugraz.at}
{}
{}

\author{Kristóf Huszár}
{Institute of Geometry, Graz University of Technology, Austria \and \url{https://kristofhuszar.github.io/}}
{kristof.huszar@tugraz.at}
{https://orcid.org/0000-0002-5445-5057}
{}
\author{Michael Kerber}
{Institute of Geometry, Graz University of Technology, Austria \and \url{https://www.geometrie.tugraz.at/kerber/}}
{kerber@tugraz.at}
{https://orcid.org/0000-0002-8030-9299}
{}
\author{Yannic Maus}
{Institute of Algorithms and Theory, Graz University of Technology, Austria \and \url{https://academia.yannicmaus.de/}}
{yannic.maus@tugraz.at}
{https://orcid.org/0000-0003-4062-6991}
{}

\authorrunning{K. Kashyap, K. Huszár,  M. Kerber, and Y. Maus} 

\Copyright{Kristóf Huszár, Kritika Kashyap, Michael Kerber, and Yannic Maus} 

\ccsdesc[500]{Theory of computation~Graph algorithms analysis}
\ccsdesc[500]{Theory of computation~Distributed algorithms}

\keywords{Distributed graph coloring, $(\Delta+1)$-vertex-coloring, LOCAL model} 

\category{} 

\relatedversion{} 

\funding{This research was partially funded by the Austrian Science Fund (FWF) 10.55776/DOC183, \url{https://doi.org/10.55776/P36280}, \url{https://doi.org/10.55776/I6915}. For open access purposes, the authors have applied a CC BY public copyright license to any author-accepted manuscript version arising from this submission.}

\begin{document}

\maketitle

\begin{abstract}
Distributed graph coloring is a central symmetry-breaking problem, yet our
understanding of the limitations of local color-reduction algorithms remains
incomplete beyond one communication round. We study color reduction in the LOCAL model without unique identifiers, where a proper input coloring provides the initial symmetry breaking on graphs of maximum degree $\Delta$.

We give characterization of the $(2\Delta+1)$-to-$(\Delta+1)$ color reduction problem for every maximum degree $\Delta$.
Our main result shows that two rounds do not suffice to reduce a proper
$2\Delta+1$-coloring to a proper $(\Delta+1)$-coloring on graphs of maximum degree $\Delta\ge4$.
This gives the first lower bound for a genuinely two-round color-reduction task in the LOCAL model and also answers the open question by Maus~\cite{Maus23} whether one can go from an $O(\Delta^2)$-coloring to a $(\Delta+1)$-coloring in two rounds.
The proof combines round elimination, neighborhood-graph arguments, and a structural analysis of the intermediate half-round problem. In contrast, for every $\Delta\leq3$, a $(2\Delta+1)$-to-$(\Delta+1)$ color reduction is possible in two rounds. For $\Delta=3$, we further establish a tight bound on the number of input colors: while a $10$-to-$4$ color reduction is possible in two rounds, an $11$-to-$4$ color reduction is not.

We complement the lower bound with a general upper bound:
for every $\Delta\ge 3$, a $(2\Delta+1)$-coloring can be reduced to a
$(2\Delta-2)$-coloring in two rounds. 
\end{abstract}

\clearpage

\tableofcontents

\clearpage
\setcounter{page}{1}
\section{Introduction and related work}
\label{sec:into}

Distributed graph coloring is one of the central problems in the area of distributed computing and has been extensively studied, e.g., \cite{linial92, SV93, BE13, BEG18, BEG21, BEK14,Ber22, BE09, BE11, BBKO21, CLP20, FHK16,RS15, GK21, MT20, Maus23, KW06, BBN26}. Given an $n$-vertex graph $G$, which also serves as the underlying communication network, the goal of this problem is to color the vertices of $G$ with \emph{few} colors such that the adjacent vertices receive different colors. 
The nodes communicate in
synchronous rounds along the edges of $G$; after each round, they may perform
arbitrary local computation based on the information gathered so far. The
complexity of a distributed coloring algorithm is the number of communication
rounds required until every node can output its color. This model is usually referred to as the LOCAL model, introduced by Linial~\cite{linial92}, where messages may be
arbitrarily large.
In this seminal paper, Linial showed that $3$-coloring ring graphs require $\Omega(\log^* n)$ rounds.  On the upper-bound side, Linial
also showed that, in $O(\log^* n)$ rounds, one can compute an
$O(\Delta^2)$-coloring of any graph of maximum degree $\Delta$. However, this
number of colors is far from the classical sequential bound: every graph of
maximum degree $\Delta$ admits a $(\Delta+1)$-coloring by a simple greedy
argument. Consequently, much of the subsequent work focused on the distributed
complexity of obtaining a $(\Delta+1)$-coloring. A standard way to separate the
dependence on $n$ from the dependence on $\Delta$ is to first compute an
$O(\Delta^2)$-coloring in $O(\log^* n)$ rounds, and then study the remaining
color-reduction task as a truly local problem: given an initial $O(\Delta^2)$-coloring, how quickly can it be reduced to $\Delta+1$ colors?\footnote{There is a separate line of research that studies the complexity of graph coloring purely as a function of $n$. After significant progress in the last couple of years, e.g., \cite{RG20,GK21,GG23,GG24},  the current state-of-the-art deterministic algorithm for $(\Delta+1)$-vertex coloring has complexity $\tilde{O}(\log^{5/3}n)$.  }

\subparagraph{What is known?} The simplest approach based on iterated simple color reduction recolors the nodes of the largest color class, i.e., reduces one color per round, resulting in an $O(\Delta^2+\log^* n)$-round algorithm to compute a $
\Delta+1$ coloring. A long line of work has improved the
dependency on $\Delta$: this was subsequently improved to $O(\Delta)$-rounds by Kuhn \cite{Kuh09}, and Elkin and Barenboim \cite{BE09} independently, which also appears in \cite{BEK14}. In a breakthrough result, Barenboim improved this dependency to $O(\Delta^{\frac{3}{4}}\log\Delta)$ in \cite{Bar15}, which was later improved significantly to $O(\sqrt{\Delta\log\Delta}\log^2\Delta)$ by Fraigniaud, Heinrich and Kosowski in \cite{FHK16} and then to $O(\sqrt{\Delta\log\Delta}\log^*\Delta)$ rounds in \cite{BEG18} by Barenboim, Elkin and Goldenberg. This is followed an improvement to $O(\sqrt{\Delta\log\Delta})$-rounds by Maus and Tonoyan \cite{MT20}. The current state-of-the-art, due to Fuchs and Kuhn \cite{fk26} achieves a dependency of $O(\sqrt{\Delta} )$ by combining the list coloring subroutine of \cite{BE09} and the degree reduction framework of \cite{FHK16}.

The lower-bound side is much less understood. A number of works characterize
what can and cannot be achieved in one round
\cite{Maus23,HKMS16,KW06,SV93}, and Maus' one-round lower bound
\cite{Maus23} in particular rules out reducing an $O(\Delta^2)$-coloring to a
$(\Delta+1)$-coloring in a single round. Beyond one round, however, essentially
no LOCAL lower bounds were known, except for Linial's work \cite{linial92} for the special case of $
\Delta=2$. The only general multi-round lower bound for
color reduction is due to Hefetz, Kuhn, Maus, and Steger~\cite{HKMS16}, who prove an
$\Omega(\Delta^{1/3})$ lower bound for producing a $(\Delta+1)$-coloring in the
weaker SET-LOCAL model in which nodes cannot distinguish neighbors with the same input color. For any statement beyond reasoning about a single round, their proof crucially relies on the weaker model and does not carry over to the
LOCAL model. This leaves open even the most basic two-round question, also later highlighted
by Maus~\cite{Maus23}: \emph{``Surprisingly,
there is not even a lower bound, that rules out that one can go from a $O(\Delta^2)$-coloring to a $(\Delta+1)$
coloring in two rounds.''}

\subsection{Our setting and contributions}

In this work, we resolve this open question by Maus and provide a negative answer to the possibility of a general $2$-round color reduction algorithm to obtain a $(\Delta+1)$-coloring in the anonymous LOCAL model where nodes do not have unique identifiers. More precisely, we define an $m'$-to-$m$ color-reduction algorithm that starts from a proper
$m'$-coloring and has to produce a proper $m$-coloring, where $m<m'$. We refer to this problem as computing a \emph{$m$-coloring} and show the following theorem. 

\begin{restatable}{theorem}{thmMain}\label{thm:main}
There is \textbf{no} $2$-round algorithm that for all graphs with maximum degree $\Delta\ge 4$ and all input $(2\Delta+1)$-coloring computes a $(\Delta+1)$-coloring.
\end{restatable}

In other words \Cref{thm:main} states that one needs at least $3$ rounds to reduce a $(2\Delta+1)$-coloring to a proper $(\Delta+1)$-coloring.  
Its proof is technically involved and combines several
lower-bound techniques: round elimination \cite{Brandt19}, neighborhood-graph arguments, and problem-specific combinatorial reasoning.
Prior to this work, techniques either yielded only one-round impossibility results or multi-round lower bounds that applied only to weaker models and did not extend to two-round algorithms in LOCAL, or Linial's LB which says we need at most  $2^{2^{2^{2^m}}}$ colors in the input coloring to compute an $m$-coloring in $2$ rounds.
Our proof bridges this gap and gives the first LOCAL lower bound for genuinely two-round color reduction.

However, when $\Delta\le 3$ the graphs show a different behavior. When $\Delta=2$ we can obtain a $(2\Delta+1)$-to-$(\Delta+1)$-color-reduction just by applying the simple color reduction twice. When $\Delta=3$, we show that even a $(3\Delta+1)$-to-$(\Delta+1)$-color-reduction is possible in two rounds. Therefore, the impossibility result in \cref{thm:main} does not hold when $\Delta\le 3$, giving the following result.

\begin{restatable}{theorem}{thmmainle}\label{thm:mainle3}
There is a $2$-round algorithm that for all graphs with maximum degree $\Delta\leq 3$ and all input $(2\Delta+1)$-coloring computes a $(\Delta+1)$-coloring. 
\end{restatable}

However, when $\Delta=3$ we show that $(3\Delta+1)$-to-$(\Delta+1)$ is the best one can do in two rounds. We prove that $(3\Delta+2)$-to-$(\Delta+1)$-color reduction is not possible.

\begin{restatable}{theorem}{thmmainthree}\label{thm:main3}
There is no $2$-round algorithm that for all graphs with maximum degree $\Delta= 3$ and all input $(3\Delta+2)$-coloring computes a $(\Delta+1)$-coloring.
\end{restatable}

Note that the characterization of one-round algorithms \cite{Maus23} shows that for $\Delta\ge 3$ one can reduce at most a single color per round, as long as the number of input colors is less than $2\Delta+2$. Hence, applying the best one-round color-reduction procedure~\cite{Maus23} twice can reduce only two colors.
 The next theorem shows that there is a two-round algorithm that outperforms two (independent) iterations of the best one-round color reduction algorithm.\footnote{Of course one can \emph{cheat} and simulate any $2$-round algorithm with two $1$-round algorithms: After the first round, each node output a intermediate color that encodes the full state of its respective $1$-hop neighborhood in its output color. When we say \emph{best} $1$-round coloring algorithm, it should also be a meaningful coloring with few colors after $1$ round.} 

\begin{restatable}{theorem}{twoRoundDelta}
\label{thm:twoRoundDelta}
For any $\Delta\geq 3$, there is a $2$-round color reduction algorithm that, given a graph with maximum degree at most $\Delta$ and a $(2\Delta+1)$-input coloring computes a $(2\Delta-2)$-coloring. 
 
\end{restatable}

\subsection{Further related work}

In the introduction we already discussed upper and lower bounds for distributed color
reduction with more than \(\Delta+1\) colors. Linial's classical lower bound has also been
reproved using topological methods~\cite{FP24}. Linial's argument can be viewed as round
elimination, but after two rounds it leads to a doubly exponential blow-up  in the number of colors, and therefore only yields comparatively coarse two-round color-reduction
bounds.

Another line of work studies coloring with number of colors below the sequential greedy thresholds~\cite{JMS25}.
For example, Chang proved an \(\Omega(\log n)\) lower bound for
\(\Delta\)-coloring~\cite{Chang2016a}, and related lower bounds are known for edge coloring
with fewer than \(2\Delta-1\) colors~\cite{SmallPalettes,ExponentialSeparation}. These
problems are different in nature from the problem studied in this paper and also have $\Omega(\log\log n)$ round lower bounds for randomized algorithms.

Round elimination has become a central tool for proving lower bounds for all kinds of locally checkable problems. It
has been applied, for example, to weak coloring~\cite{Brandt19}, maximal matching and
maximal independent set~\cite{Balliu2019-focs-best}, ruling
sets~\cite{Balliu2020-ruling}, sinkless orientation~\cite{BFHKLRSU_stoc16}, and several
coloring variants~\cite{BBKO22}.

Kuhn, Moscibroda, and Wattenhofer \cite{KMW16} gave a seminal lower bound for various graph problems, based on an indistinguishability-argument  of local neighborhoods, with applications to vertex-cover
approximation, maximal matching, and maximal independent set. This line of work has
recently been extended, for example, to maximal independent set on trees~\cite{BGKO22}.

\subsection{Overview of the lower bound proofs}

\begin{figure}[h]

\centering
\resizebox{\textwidth}{!}{%
\begin{tikzpicture}[
  x=1cm,y=1cm,>=Latex,
 box/.style={
    draw,
    rounded corners=1mm,
    align=center,
    minimum height=13mm,
    inner sep=3pt,
    font=\fontsize{9.5pt}{11.5pt}\selectfont,
    fill=white
},
  secframe/.style={draw,rounded corners=2.5mm,line width=.9pt,inner sep=3mm},
  dep/.style={-{Latex[length=2mm]},line width=.55pt,draw=black!75},
  heading/.style={font=\bfseries\Large,inner sep=1pt,anchor=north},
  case/.style={box,minimum height=15mm,text width=3.35cm},
  subcase/.style={box,minimum height=14mm,text width=2.95cm}
]
\colorlet{sone}{blue!8}
\colorlet{soneborder}{blue!55!black}
\colorlet{stwo}{teal!10}
\colorlet{stwoborder}{teal!60!black}
\colorlet{sthree}{orange!12}
\colorlet{sthreeborder}{orange!70!black}
\colorlet{sfour}{violet!10}
\colorlet{sfourborder}{violet!65!black}

\node[box,draw=soneborder,text width=5.6cm] (disjsupp) at (-6.5,2.1)
 {\cref{lem:gendisjointSupport}\\[.8mm] Disjoint opposite supports};
\node[box,draw=soneborder,text width=5.6cm] (disjint) at (0,2.1)
 {\cref{lem:genintBandintB'disjoint}\\[.8mm] Pairwise disjoint intersections};
\node[box,draw=soneborder,text width=5.6cm] (normal) at (6.5,2.1)
 {\cref{lem:gennormalform}\\[.8mm] Normal form: $a$-blockers for every $a\in \op$ and  $b\in\ip_\emptyset$};

\node[box,draw=soneborder,text width=6.5cm] (thick) at (-6.5,0)
 {\cref{lem:gennotThickonBoth}\\[.8mm] No thick--thick edge};
\node[box,draw=soneborder,text width=6.5cm] (size) at (6.5,0)
 {\cref{lem:gensizeofCinB1}\\[.8mm] $\ip_0$ edge: $|\bigcap C|\le1$ for every $C$ in the output labels};
\node[box,draw=soneborder,text width=6.5cm] (unique) at (-6.5,-2.1)
 {\cref{lem:gensmallIntersectionAlmostThick}\\[.8mm] Small color: unique thin $\ip_0$-half-edge};
\node[box,draw=soneborder,text width=6.5cm] (align) at (6.5,-2.1)
 {\cref{lem:gen233}\\[.8mm] Thin collection $\Rightarrow$ shared singleton};
\coordinate (structtop) at ([yshift=6mm]normal.north);

\node[box,draw=stwoborder,text width=4.2cm] (count) at (-10.5,-4.95)
 {\cref{lem:genatmost3small}\\[.8mm] $2\le s\le3$};
\node[box,draw=stwoborder,text width=4.2cm] (exact) at (-5.35,-4.95)
 {\cref{lem:genDelta67exactly3small}\\[.8mm] $\Delta\ge6$: $s=3$};
\node[box,draw=stwoborder,text width=4.2cm] (cycle) at (-.2,-4.95)
 {\cref{lem:genThinDirectionDelta67}\\[.8mm] $s=3$: directed thin cycle};
\coordinate (globaltop) at ([yshift=6mm]count.north);
\node[box,draw=sthreeborder,text width=4.25cm] (rep5) at (5.55,-4.95)
 {\cref{lem:genDelta5repeatedb}\\[.8mm] $\Delta=5$: triple overlap $\ge2$};
\node[box,draw=sthreeborder,text width=4.25cm] (rep4) at (10.7,-4.95)
 {\cref{lem:genRepeatedBDelta4}\\[.8mm] $\Delta=4$: pairwise overlap $\ge2$};
\coordinate (reptop) at ([yshift=6mm]rep5.north);

\node[case,draw=sfourborder] (th8) at (-10.7,-11.0)
 {\cref{thm:genDelta8}\\[.8mm] Impossibility for $\Delta\ge8$};
\node[case,draw=sfourborder] (th7) at (-6.7,-11.0)
 {\cref{thm:Delta7}\\[.8mm]Impossibility for $\Delta=7$};
\node[case,draw=sfourborder] (th6) at (-2.7,-11.0)
 {\cref{thm:Delta6}\\[.8mm]Impossibility for $\Delta=6$};
\node[case,draw=sfourborder,text width=5.5cm] (th5) at (3.15,-11.0)
 {\cref{thm:Delta5}\\[.8mm]Impossibility for $\Delta=5$};
\node[case,draw=sfourborder,text width=5.5cm] (th4) at (9.85,-11.0)
 {\cref{thm:Delta4}\\[.8mm]Impossibility for $\Delta=4$};

\node[subcase,draw=sfourborder] (l52) at (1.48,-8.5)
 {\cref{lem:genDelta5exactly2}\\[.7mm] Impossibility for $s=2$};
\node[subcase,draw=sfourborder] (l53) at (4.82,-8.5)
 {\cref{lem:genDelta5exactly3}\\[.7mm] Impossibility for $s=3$};
\node[subcase,draw=sfourborder] (l42) at (8.18,-8.5)
 {\cref{lem:B12large}\\[.7mm]Impossibility for $s=2$};
\node[subcase,draw=sfourborder] (l43) at (11.52,-8.5)
 {\cref{lem:B11large}\\[.7mm]Impossibility for $s=3$};
\coordinate (casetop) at ([yshift=6mm]l52.north);

\begin{scope}[on background layer]
\node[secframe,fill=sone,draw=soneborder,fit=(disjsupp)(disjint)(normal)(thick)(size)(unique)(align)(structtop)] (struct) {};
\node[secframe,fill=stwo,draw=stwoborder,fit=(count)(exact)(cycle)(globaltop)] (global) {};
\node[secframe,fill=sthree,draw=sthreeborder,fit=(rep5)(rep4)(reptop)] (repeat) {};
\node[secframe,fill=sfour,draw=sfourborder,fit=(th8)(th7)(th6)(th5)(th4)(l52)(l53)(l42)(l43)(casetop)] (cases) {};
\end{scope}

\draw[dep] (disjsupp) -- (thick);
\draw[dep] (disjsupp) -- (disjint);
\draw[dep] (disjint) -- (normal);
\draw[dep] (normal) -- (size);
\draw[dep] (thick) -- (unique);
\draw[dep] (size) -- (align);
\draw[dep] (align) -- (unique);
\draw[dep] (unique.south west) to[out=-110,in=90] (count.north);
\draw[dep] (unique.south east) to[out=-65,in=90] (cycle.north);
\draw[dep] (count) -- (exact);
\draw[dep] (align.south west) to[out=-95,in=90] (rep5.north);
\draw[dep] (align.south east) to[out=-65,in=90] (rep4.north);

\draw[dep] (exact.south west) to[out=-100,in=65] (th8.north);
\draw[dep] (exact.south) to[out=-100,in=110] ([xshift=-3mm]th7.north);
\draw[dep] (exact.south east) to[out=-70,in=115] ([xshift=-4mm]th6.north);
\draw[dep] (cycle.south west) to[out=-125,in=80] ([xshift=4mm]th7.north);
\draw[dep] (cycle.south) to[out=-95,in=80] ([xshift=4mm]th6.north);

\draw[dep] (cycle.south east) to[out=-45,in=110] ([xshift=-4mm]l53.north);
\draw[dep] ([xshift=14mm]cycle.south) to[out=-30,in=115,looseness=.85] ([xshift=-4mm]l43.north);
\draw[dep] (rep5.south) to[out=-90,in=70] ([xshift=4mm]l53.north);
\draw[dep] (rep4.south) to[out=-90,in=70] ([xshift=4mm]l43.north);

\draw[dep] (l52.south) -- (l52.south |- th5.north);
\draw[dep] (l53.south) -- (l53.south |- th5.north);
\draw[dep] (l42.south) -- (l42.south |- th4.north);
\draw[dep] (l43.south) -- (l43.south |- th4.north);

\node[heading,text=soneborder] at ([yshift=-1mm]struct.north) {Structural properties};
\node[heading,text=stwoborder] at ([yshift=-1mm]global.north) {Bounding the number of small colors $s$};
\node[heading,text=sthreeborder] at ([yshift=-1mm]repeat.north) {Repeated $\ip_0$-colors};
\node[heading,text=sfourborder,font=\bfseries\normalsize,anchor=north west] at ([xshift=3mm,yshift=-1mm]cases.north west) {Final case analysis};
\node[font=\small,anchor=north west,align=left] at ([xshift=1mm,yshift=-2mm]cases.south west)
 {$s$: number of small colors in $\ip_0$. };
\end{tikzpicture}%
}
\caption{Dependency structure of the lemmas and theorems used to prove 
the lower bound for $\Delta\geq 4$. An arrow from one lemma to another 
indicates that the former is used in the proof of the latter. Transitive 
dependencies and recurring applications of the foundational lemmas are 
omitted for readability. The blue box contains the structural properties 
derived from the constraints of $\Pi_{1.5}$ and the normalisation of 
the algorithm. These properties are used to bound the number of small 
colors in $\ip_0$ and to characterize the cyclicity of their thin 
half-edges, as shown in the green box. The orange box contains the
structural properties of small colors obtained by considering neighborhoods with repeated 
$\ip_0$-colors for $\Delta=5$ and $\Delta=4$. Finally, the purple box 
contains the case-wise proofs that contradict the existence of a 
$0.5$-round algorithm solving $\Pi_{1.5}$ for $\Delta\geq 4$.}
\label{fig:proofStructureDeltaGeqFour}
\end{figure}
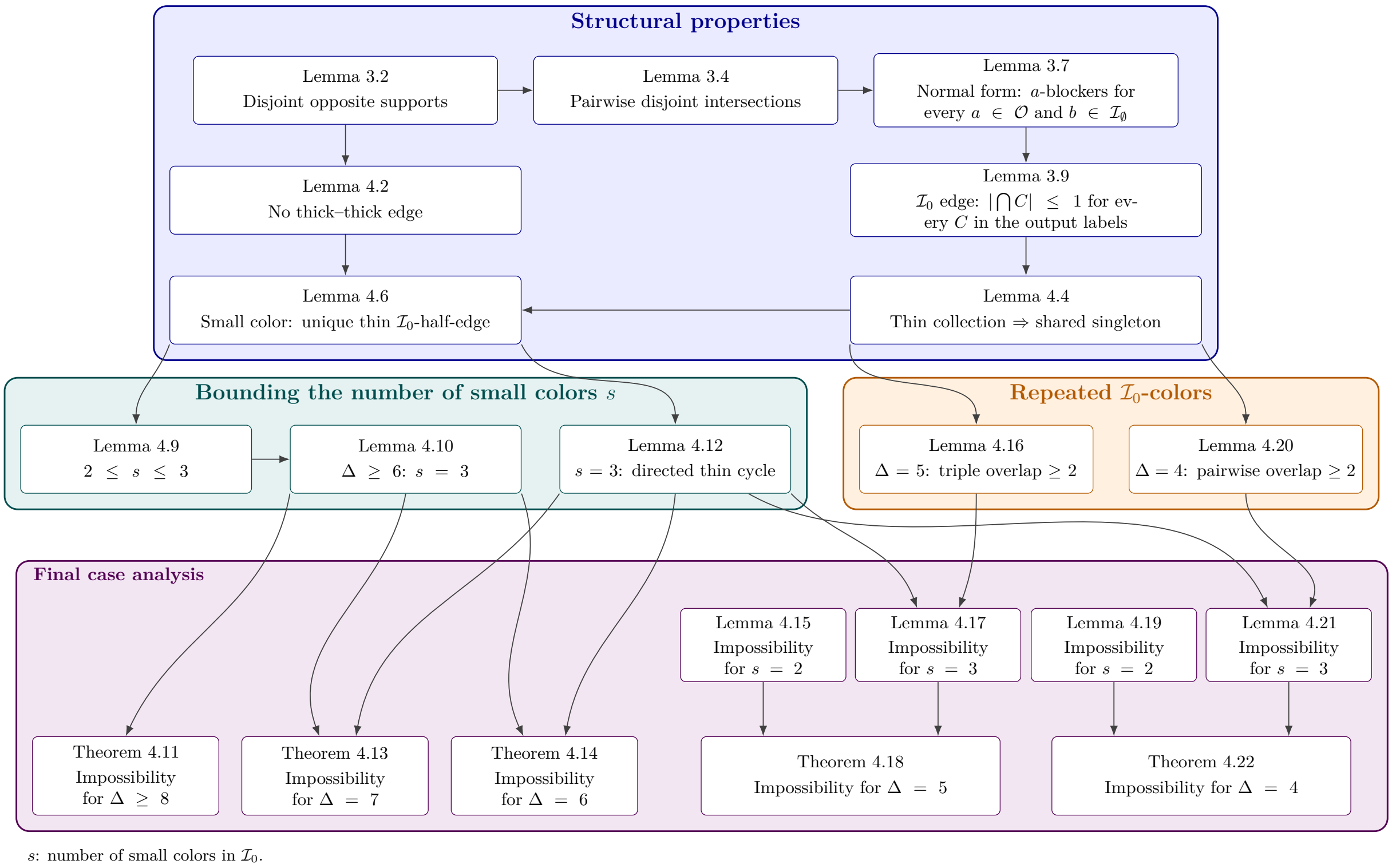

We prove the \Cref{thm:main} and \cref{thm:main3} by contradiction by assuming that there exists such a two-round distributed algorithm. As mentioned, our proof uses a combination of round elimination and neighborhood graph-type arguments as well as combinatorial arguments. Since the proof is fairly technical, refer to \cref{fig:proofStructureDeltaGeqFour} for a visual overview of dependencies of various structural properties and results that lead to the final contradictions.

\paragraph*{From two-round algorithms to half-edge outputs using round elimination}
\emph{Round elimination} is a lower bound technique for locally checkable graph problems like graph coloring. 
It has been applied to many problems, e.g., MIS and bounded out-degree dominating set on trees, ruling sets, $\Delta$-coloring (on $\Delta$-regular trees), arbdefective coloring and defective coloring \cite{BBKO21, BBO22, BBKO22, BBKOS25} etc. In a nutshell, it converts an algorithm using $t$ rounds into an algorithm using fewer rounds for a derived problem. One
full application removes one round: a $t$-round algorithm for a problem $\Pi_0$
gives a $(t-1)$-round algorithm for a new problem $\Pi_1$. One way to rule out the existence of a two round algorithm for some problem $\Pi_0$ is to derive problem $\Pi_2$ by applying round elimination twice and show that it cannot be solved in zero rounds.  Unfortunately, $\Pi_2$ is poorly understood when $\Pi_0$ is the $(\Delta+1)$-coloring problem. To understand why it is useful, we  look 
at the details of round elimination. Formally, each edge is split into two half-edges, one for each endpoint, and the algorithm must assign compatible outputs to them: to solve the local problem at hand the outputs on all half-edges incident to a node must satisfy the node constraint, while the two outputs associated with the two sides of an edge must satisfy the edge constraint. Then the aforementioned round elimination transformation actually happens in two half-steps. Between $\Pi_0$ and $\Pi_1$ there
is an intermediate problem, which we denote by $\Pi_{0.5}$. If $\Pi_0$ is
solvable in $t$ rounds, then $\Pi_{0.5}$ is solvable in $t-0.5$ rounds. Half-round algorithms are best understood as placing the computing entities on edges: For example in a $0.5$-round algorithm, each edge decides the outputs on its two half-edges by inspecting only the input colors of its endpoints, rather than the full local view of either endpoint.

The price of applying the round elimination procedure is an exponential blow-up in complexity per half-step to describe the derived problems. 
We apply three half-steps of the standard round elimination \cite{Brandt19} to the original 
color reduction problem $\Pi_0$ to obtain the problem $\Pi_{1.5}$.
The existence of a two-round algorithm for $\Pi_0$ implies the
existence of a $0.5$-round algorithm for $\Pi_{1.5}$.
The advantage of considering $\Pi_{1.5}$ is that the output on 
a half-edge depends only on its two endpoints.
However, these outputs must be compatible with every possible
one-hop neighborhood in which the half-edge can appear.
Hence, instead of reasoning about the behavior of an algorithm
in different rounds, we can reason about how an output assignment should look like in order to satisfy all constraints of $\Pi_{1.5}$ and show that no such assignment can exist.

\paragraph*{The problem $\Pi_{1.5}$}
We denote the input color space by $\ip$ and the output color 
space by $\op$. In our model, nodes do not have unique identifiers; instead, a proper input coloring is given as symmetry-breaking information. Hence, throughout our arguments, we identify nodes with their input colors and use the terms 
node and input color interchangeably. 
In particular, a  $0.5$-round algorithm assigns a fixed output label to each 
half-edge $x\half y$ for every pair of distinct input colors 
$x,y\in\ip$. Note that, since in our model of computation the nodes do not have unique IDs, we do not need the input graphs to be of girth $\geq 4$ as required by \cref{thm:brandt19}.

An output label of $\Pi_{1.5}$ is a family of collections of 
nonempty subsets of $\op$. The node constraint requires that 
for every possible neighborhood of a node, we can choose one 
collection from the output label of each incident half-edge 
such that, regardless of which set is subsequently chosen from 
each of these collections, the chosen sets have a common 
output color.  We call such a tuple of collections a 
\emph{witness tuple} for the given neighborhood. In contrast, the edge constraint requires that 
for every pair of collections, one from each of the output 
labels on opposite half-edges, there exist two disjoint sets, 
one from each collection. See \Cref{fig:nodeConstraint,fig:edgeConstraint} for example collections together with satisfied and non-satisfied node and edge constraints. 

\newcommand{\outnode}[1]{%
\tikz[baseline=(x.base)]{
  \node[
    circle,
    draw,
    fill=myblue,
    minimum size=4.8mm,
    inner sep=0pt,
    text=black,
    font=\bfseries\scriptsize
  ] (x) {$#1$};
}%
}

\newcommand{\outhfig}[2]{\outh[\outnode{#1}][\outnode{#2}]}

\begin{figure}[h]
\centering
\small
\renewcommand{\arraystretch}{1.35}
\setlength{\tabcolsep}{4pt}

\begin{tabular}{@{}p{0.46\linewidth}@{\hspace{0.8em}}|@{\hspace{0.8em}}p{0.46\linewidth}@{}}

\textbf{Ex 1. With witness tuple}
&
\textbf{Ex 2. Without witness tuple}
\\[0.5em]

$
\begin{aligned}
\outhfig{6}{1}
&=
\{\{\{2,3,4,5\}\}\}
\end{aligned}
$
&
$
\begin{aligned}
\outhfig{6}{1}
&=
\{\{\{2,3,4,5\}\}\}
\end{aligned}
$
\\[1.0em]

$
\begin{aligned}
\outhfig{6}{3}
&=
\{\{\{1,2,4,5\}\}\}
\end{aligned}
$
&
$
\begin{aligned}
\outhfig{6}{3}
&=
\{\{\{1,2,4,5\}\}\}
\end{aligned}
$
\\[1.0em]

$
\begin{aligned}
\outhfig{6}{7}
&=
\left\{
\begin{array}{l}
\{\{2,5\},\{5\}\},\\
\{\{1,5\},\{2,3\}\},\\
\{\{3,5\},\{1,3\}\}
\end{array}
\right\}
\end{aligned}
$
&
$
\begin{aligned}
\outhfig{6}{7}
&=
\left\{
\begin{array}{l}
\{\{1,2,3\}\},\\
\{\{1,5\},\{3,4\}\},\\
\{\{4,5\},\{1,3\},\{2\}\}
\end{array}
\right\}
\end{aligned}
$
\\[1.4em]

$
\begin{aligned}
\outhfig{6}{8}
&=
\left\{
\begin{array}{l}
\{\{1,5\},\{2,5\}\},\\
\{\{2,3\},\{3,4,5\}\},\\
\{\{1,3\},\{3\}\},\\
\{\{1\},\{2\}\}
\end{array}
\right\}
\end{aligned}
$
&
$
\begin{aligned}
\outhfig{6}{8}
&=
\left\{
\begin{array}{l}
\{\{1,5\},\{2,5\}\},\\
\{\{2,3\},\{3,4,5\}\},\\
\{\{1,3\},\{3\}\},\\
\{\{1\},\{2\}\}
\end{array}
\right\}
\end{aligned}
$

\end{tabular}

\caption{Node constraints of $\Pi_{1.5}$ for $\Delta=4$, $\ip=\{1,\dots,9\}$ and $\op=\{1,\dots, 5\}$. The figure shows possible output labels for vertex $6$ with neighbors $1$, $3$, $7$, and $8$. The first example would satisfy the node constraint and result in a witness tuple, the labels in the second example are not a solution to $\Pi_{1.5}$ at this node. }
\label{fig:nodeConstraint}
\end{figure}

\begin{figure}[h]
\centering
\small
\renewcommand{\arraystretch}{1.35}
\setlength{\tabcolsep}{4pt}

\begin{tabular}{@{}p{0.46\linewidth}@{\hspace{0.8em}}|@{\hspace{0.8em}}p{0.46\linewidth}@{}}

\textbf{Satisfied edge $\{1,6\}$}
&
\textbf{Unsatisfied edge $\{7,8\}$}
\\[0.5em]

$
\begin{aligned}
\outhfig{1}{6}
&=
\{\{\{1\}\}\}
\end{aligned}
$
&
$
\begin{aligned}
\outhfig{7}{8}
&=
\left\{
\begin{array}{l}
\{\{1,2\},\{2,4\}\},\\
\{\{1,3\},\{4,5\}\},\\
\{\{2,3\},\{2,4\}\}
\end{array}
\right\}
\end{aligned}
$
\\[1.2em]

$
\begin{aligned}
\outhfig{6}{1}
&=
\{\{\{2,3,4,5\}\}\}
\end{aligned}
$
&
$
\begin{aligned}
\outhfig{8}{7}
&=
\left\{
\begin{array}{l}
\{\{3,5\}\},\\
\{\{2\}\}
\end{array}
\right\}
\end{aligned}
$

\end{tabular}

\caption{Edge constraints of $\Pi_{1.5}$ for $\Delta=4$, $\ip=\{1,\dots,9\}$ and $\op=\{1,\dots, 5\}$. 
The left column shows a satisfied edge constraint for the edge $\{1,6\}$. 
The right column shows an unsatisfied edge constraint for the edge $\{7,8\}$, since the collection $\{\{2\}\}\in \outh[8][7]$ contains no set disjoint from every set in $\{\{1,2\},\{2,4\}\}\in \outh[7][8]$.}

\label{fig:edgeConstraint}
\end{figure}

The proof extracts several structural claims from these constraints for $\Pi_{1.5}$, 
\emph{where we emphasize that the remainder of this overview deliberately glosses over several crucial definitional details and should therefore not be used as a formal reference.}  

\paragraph*{Supports, intersections, and blockers.}

Since the outputs of $\Pi_{1.5}$ are nested sets of sets of sets of the ground set $\op$ which makes it very complicated to find any useful structure in them.
To aid this problem, with each half-edge
$x\rightharpoonup y$ we associate a summary of its output colors, which we call its
\emph{support} (denoted by $\Supp(x\half y)$). The support contains the colors that can be
guaranteed to be present in every set of some collection in
the output of the half-edge. More formally, $\Supp(x\half y)= \underset{C\in \outh[x][y]}{\bigcup}\insect C$. Thus the support is a projection of the nested
\(\Pi_{1.5}\)-label back to ordinary colors. However, in order to explore the possible structural properties associated with the nodes, we also summarise the outputs associated with all possible half-edges incident to a color $x$ and call it the \emph{intersection} of a color (denoted by $\Int(x)$). More formally, $\Int(x)=\underset{u  \in \ip\setminus \{x\}}{\bigcap} \Supp(x\half u)$.

The edge constraint forces these supports of the opposite half-edges to be disjoint. Thus if an output color $a\in \op$ appears in the support of a half edge $y\half x$ then $y$ blocks the color $a$ to be present in the support of $x\half y$. We call such a color $y$ an \emph{$a$-blocker} for $x$ (for clarity we denote an $a$-blocker by $y_a$).
Moreover, for any two input colors their intersections are also disjoint.
Since the number of input colors is much larger than the
number of output colors, many input colors necessarily have
empty intersections. These are the colors that are of
particular interest to us.

We further show that we can assume our hypothetical algorithm
to be in a normal form. In this normal form, for every input
color $x$ with an empty intersection there exists an $a$-blocker for every $a\in\op$.
The existence of blockers allows us to construct neighborhoods
in which specific output colors are excluded, thereby forcing
the algorithm to exhibit certain structural properties on
the remaining half-edges.

\paragraph*{The lower bound for $\Delta\geq 4$.}
To prove the impossibility of a two-round $(2\Delta+1)$-to-$(\Delta+1)$
color reduction, we focus on a set $\ip_0$ of $\Delta$ input colors
with empty intersections.

One of the main ways that we distinguish between collections in an output label is by categorising them into \emph{thick} and \emph{thin} collections. A collection is thick if every set in it contains at least $\Delta-1$ output colors, and thin otherwise. Intuitively, thick collections provide more
flexibility in satisfying the node constraint, whereas thin collections, contain at least one small set of colors and therefore if it has to witness a node constraint it forces restrictions on the
collections on the remaining half-edges of a node. However, the edge constraint prevents the outputs on opposite half-edges from both containing
a thick collection. Consequently, for every pair of distinct
input colors, at least one of the opposite half-edges must be
thin, meaning that all collections in its output are thin.

We further distinguish between \emph{small} and \emph{large}
colors in $\ip_0$, depending on whether the intersection of their supports restricted to $\mathcal{I}_0$ contains at
most one or at least two output colors, respectively. In a way, large colors have more flexibility to recolor itself when its neighborhood contains only colors from $\ip_0$.

We use the restrictions provided by thin collections in neighborhoods of a
color in $\mathcal{I}_0$ consisting of $\Delta-1$ colors from
$\mathcal{I}_0$ and one $a$-blocker.
In \cref{lem:gen233} we show that the presence of a thin collection on a $\ip_0$-half-edge that witnesses the node constraint in this neighborhood forces the $\Delta-2$ witnessing collections in the remaining $\ip_0$-half-edges to have the same intersection (i.e., to contain the same element in all of their sets).
Moreover, the common color must be different from the color that is blocked by the blocker.
This forces every small color to have exactly one $\mathcal{I}_0$-half-edge where all the collections are thin and we call this a \emph{thin half-edge} (\cref{lem:gensmallIntersectionAlmostThick}).
At the same time, every pair of small colors requires at least
one thin half-edge between them. Consequently, if there are
$s$ small colors, then $\binom{s}{2}\leq s,$ which implies that there can be at most three small colors in $\mathcal{I}_0$ (\cref{lem:genatmost3small}).

Hence, at least $\Delta-3$ colors in $\mathcal{I}_0$ must be large. Since each large color requires at least two output colors in its restricted intersection and these intersections are pairwise disjoint, we obtain $2(\Delta-3)\leq \Delta+1.$ This gives us a contradiction for every $\Delta\geq 8$ (\cref{thm:genDelta8}).

For $4\leq\Delta\leq 7$, the above counting argument no longer
yields a contradiction. We therefore derive additional structural
properties of small colors and their incident thin half-edges,
partly by considering neighborhoods with repeated input colors.
Based on these properties, we perform a case analysis depending
on $\Delta$ and the number of small colors in $\ip_0$, arriving
at a contradiction in each case.
\Cref{fig:proofStructureDeltaGeqFour} illustrates the overall
structure of the proof and the dependencies between the
individual results.

\paragraph*{The lower bound for $\Delta=3$.}

When $\Delta=3$, the situation is different, as a two-round
$10$-to-$4$ color reduction is possible (\cref{thm:delta3upper}). To prove that
$11$-to-$4$ color reduction is impossible, we build upon
the structural properties of supports and intersections
established above, but develop a different argument.

\begin{figure}[h]
\centering
\resizebox{0.98\textwidth}{!}{%
\begin{tikzpicture}[
  x=1cm,y=1cm,>=Latex,
  box/.style={draw,rounded corners=1mm,align=center,
    minimum height=14mm,inner sep=3pt,font=\fontsize{11pt}{13pt}\selectfont,fill=white},
  secframe/.style={draw,rounded corners=2.5mm,line width=.9pt,inner sep=3mm},
  dep/.style={-{Latex[length=2mm]},line width=.55pt,draw=black!75},
  heading/.style={font=\bfseries\Large,inner sep=1pt,anchor=north}
]
\colorlet{sone}{blue!8}
\colorlet{soneborder}{blue!55!black}
\colorlet{stwo}{teal!10}
\colorlet{stwoborder}{teal!60!black}
\colorlet{sthree}{orange!12}
\colorlet{sthreeborder}{orange!70!black}
\colorlet{sfour}{violet!10}
\colorlet{sfourborder}{violet!65!black}

\node[box,draw=soneborder,text width=5.1cm] (opp) at (7.5,0)
 {\cref{lem:gendisjointSupport}\\[.8mm] Disjoint opposite supports};
\node[box,draw=soneborder,text width=5.1cm] (ints) at (0,0)
 {\cref{lem:genintBandintB'disjoint}\\[.8mm] Pairwise disjoint intersections};
\node[box,draw=soneborder,text width=5.1cm] (normal) at (-7.5,0)
 {\cref{lem:gennormalform}\\[.8mm] Normal form:\\ existence of blockers};
\node[box,draw=soneborder,text width=5.1cm] (size) at (-3.75,-2.25)
 {\cref{lem:gensizeofCinB1}\\[.8mm] $\ip_0$ edge: $|\bigcap C|\le1$ for every $C$ in the output labels};
\node[box,draw=soneborder,text width=5.1cm] (hall) at (3.75,-2.25)
 {\cref{lem:gen233}\\[.8mm] Thin collection $\Rightarrow$ shared singleton};
\coordinate (commontop) at ([yshift=7mm]ints.north);

\node[box,draw=stwoborder,text width=5.1cm] (align) at (-0.5,-6.0)
 {\cref{lem:delta3ThinImplyCommonInt}\\[.8mm] Thin collection $\Rightarrow$ shared singleton};
\node[box,draw=stwoborder,text width=5.1cm] (nothick) at (-7.0,-6.0)
 {\cref{obs:delta3OppositeThick}\\[.8mm] Thick half-edge $\Rightarrow$ singleton witness on the opposite side};
\node[box,draw=stwoborder,text width=5.1cm] (atmost) at (-0.5,-8.6)
 {\cref{cor:delta3AtmostOneThinGen}\\[.8mm] Empty intersection of three supports\\$\Rightarrow$ at most one thin collection in the witness};
\node[box,draw=stwoborder,text width=5.1cm] (thick) at (-7.0,-8.6)
 {\cref{lem:delta3superThinimplySup2}\\[.8mm] Thick $C$ on $x\half y$:\\$|\Supp(y\half z)\setminus\bigcap C|\ge2$};
\coordinate (structtop) at ([yshift=7mm]align.north);

\node[box,draw=sthreeborder,text width=5.1cm,minimum height=18mm] (other) at (7.5,-6.0)
 {\cref{lem:delta3AllYsareBlockerForbandthick}\\[.8mm] Support of $\ip_1$to $\ip_0$ half-edge of size $\le1$ $\Rightarrow$\\remaining incident $\ip_0$-half-edges thick};
\node[box,draw=sthreeborder,text width=5.1cm,minimum height=18mm] (support) at (7.5,-8.6)
 {\cref{lem:delta3SuppSizeofb}\\[.8mm] Thin from $\ip_1$ to $\ip_0$:\\support $\ge3$, overlap $\ge2$};
\coordinate (boundstop) at ([yshift=7mm]other.north);

\node[box,draw=sfourborder,text width=20.1cm,minimum height=17mm] (final) at (0.25,-12.8)
 {\cref{thm:main3}\\[.8mm]
  Impossibility of $11\rightarrow 4$ color reduction in two rounds};
\coordinate (finaltop) at ([yshift=7mm]final.north);

\begin{scope}[on background layer]
\node[secframe,fill=sone,draw=soneborder,fit=(opp)(ints)(normal)(size)(hall)(commontop)] (common) {};
\node[secframe,fill=stwo,draw=stwoborder,fit=(align)(nothick)(atmost)(thick)(structtop)] (struct) {};
\node[secframe,fill=sthree,draw=sthreeborder,fit=(other)(support)(boundstop)] (bounds) {};
\node[secframe,fill=sfour,draw=sfourborder,fit=(final)(finaltop)] (result) {};
\end{scope}

\draw[dep] (opp) -- (ints);
\draw[dep] (ints) -- (normal);
\draw[dep] (normal.south) to[out=-70,in=155] (size.north west);
\draw[dep] (size.south) to[out=-70,in=115] ([xshift=-12mm]align.north);
\draw[dep] (hall.south) to[out=-110,in=65] ([xshift=12mm]align.north);
\draw[dep] (align) -- (atmost);
\draw[dep] (nothick) -- (thick);
\draw[dep,rounded corners=3mm] (normal.west) -- (-10.9,0) |- (thick.west);
\draw[dep] (align.east) -- (other.west);
\draw[dep] (atmost.east) -- (support.west);
\draw[dep] (thick.south) to[out=-25,in=190,looseness=1.50] (0,-10.3)
  to[out=0,in=-120] (support.south west);
\draw[dep,rounded corners=3mm] (other.east) -- (10.85,-6.0)
  -- (10.85,-12.8) -- (final.east);
\draw[dep] (support.south) -- (support.south |- final.north);

\node[heading,text=soneborder] at ([yshift=-1mm]common.north) {Structural properties};
\node[heading,text=stwoborder,anchor=north west] at ([xshift=3mm,yshift=-1mm]struct.north west) {Properties of $\ip_0$-half-edges};
\node[heading,text=sthreeborder,anchor=north west] at ([xshift=3mm,yshift=-1mm]bounds.north west) {Properties of $\ip_1$-half-edges};
\node[heading,text=sfourborder] at ([yshift=-1mm]result.north) {Final contradiction};
\end{tikzpicture}%
}
\caption{Dependency structure of the lemmas used to prove the lower bound for $\Delta=3$. An arrow from one result to another indicates that the former is used in the proof of the latter. Transitive dependencies and recurring applications of the foundational lemmas are omitted for readability. The blue box contains the common structural properties and normalisation. The green box contains the structural properties of $\ip_0$-half-edges, while the orange box characterizes the supports and thickness of half-edges incident to colors in $\ip_1$. Finally, the purple box combines these properties with the bound $|\ip_1|\ge3$ to contradict the existence of a two-round $11\to4$ color-reduction algorithm.}
\label{fig:proofStructureDeltaThree}
\end{figure}
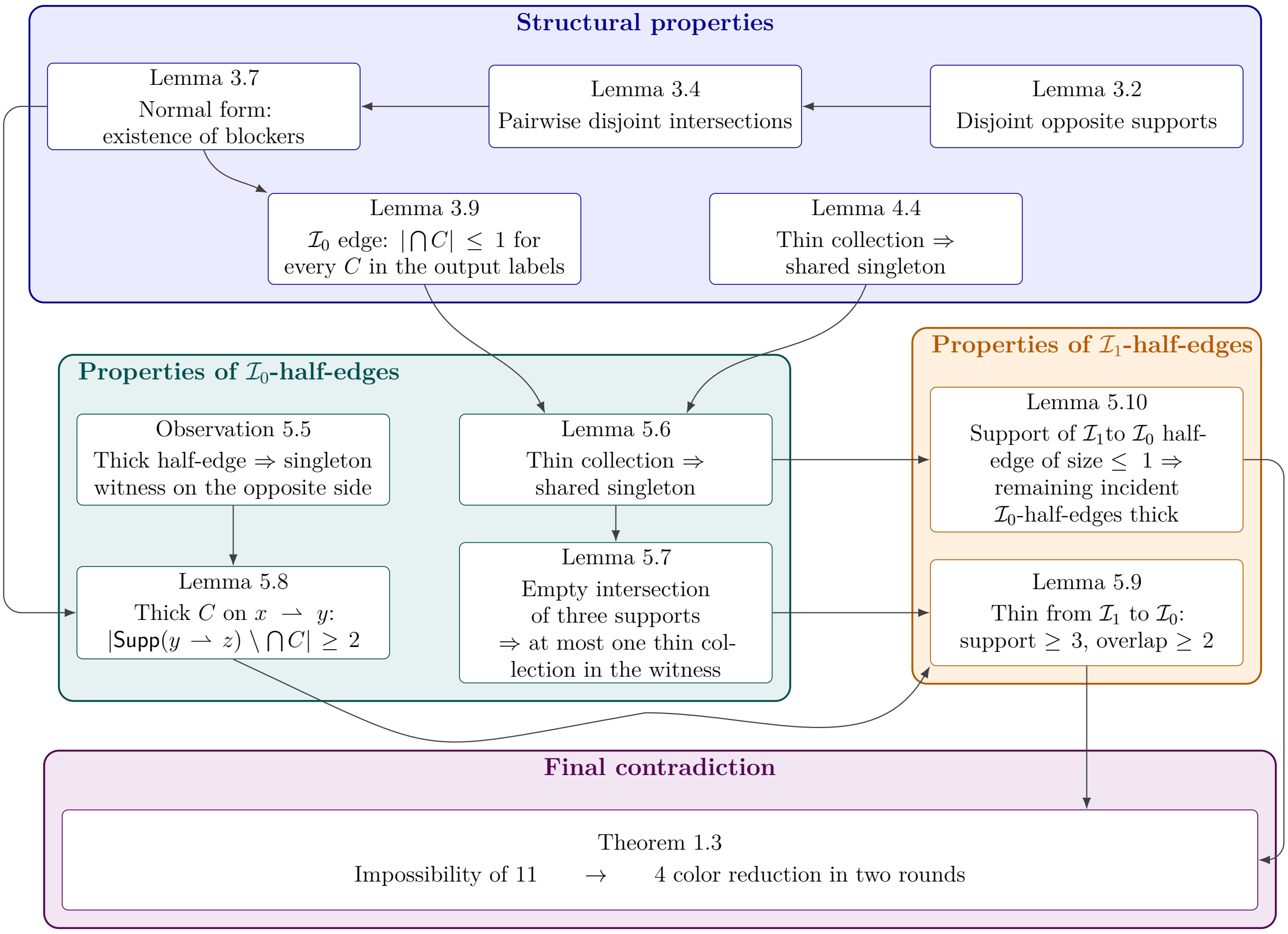

Since there are eleven input colors and four output colors,
we can fix a set $\ip_0$ of seven input colors with empty
intersections. Unlike the case of $\Delta\geq 4$, we further
restrict our attention to the colors in $\ip_0$ whose
intersections remain empty even when restricted to $\ip_0$.
We denote this set of colors by $\ip_1=\{b\in\ip_0\mid\Int^{\ip_0}(b)=\emptyset\}.$
Since the restricted intersections of the colors in $\ip_0$
are pairwise disjoint, at most four of them can be nonempty.
Consequently, $\ip_1$ contains at least three colors.
Our goal is to show that three such colors cannot coexist
in a valid output assignment.

For $\Delta=3$, we redefine thick collections as collections
in which every set contains at least three output colors.
As before, opposite half-edges cannot both be thick.
Moreover, we establish a similar property of thin collections
as for $\Delta\geq 4$: in a witness tuple associated with
a neighborhood consisting entirely of colors in $\ip_0$,
the presence of a thin collection forces the intersections
of the other two collections to contain the same
output color in each of its sets (\cref{lem:delta3ThinImplyCommonInt}).
Consequently, if the supports of the three
half-edges have an empty common intersection, at most one
collection in a witness tuple can be thin (\cref{cor:delta3AtmostOneThinGen}).

We observe that if the output label of a half-edge $x\half y$
contains a thick collection $C$, since there are only four
output colors, every collection on the opposite half-edge
must contain a singleton that witnesses the edge constraint
with $C$. In a neighborhood of $y$ containing $x$ and another
color $z\in\ip_0$, this singleton forces the support of
$y\half z$ to contain at least two colors other than the colors in $\insect C$ (\cref{lem:delta3superThinimplySup2}).

Combining these properties of thick and thin half-edges,
we show that whenever a color $b\in\ip_1$ has a thin
half-edge $b\half b'$ towards a color in $b'\in \ip_0$, its
support must have at least three colors and an overlap of size at least two with the support of every other $\ip_0$-half-edge incident on $b$ (\cref{lem:delta3SuppSizeofb}).

Finally, in \cref{thm:main3} we show that these structural properties cannot hold simultaneously for three distinct colors
$b_1,b_2,b_3\in\ip_1$.
Without loss of generality, assume that $b_1\half b_2$
is thin. Its support contains at least three output colors,
and hence the support of the opposite half-edge
$b_2\half b_1$ contains at most one.
Using the empty restricted intersection of $b_2$, we show
that this forces all other $\ip_0$-half-edges incident on
$b_2$ to be thick, in particular $b_2\half b_3$.
The thick half-edge $b_2\half b_3$ forces the support of
$b_3\half b_1$ to contain at least two output colors.
At the same time, the thin half-edge $b_1\half b_2$
forces the support of $b_1\half b_3$ to contain at least
two output colors. Since at least one of the opposite
half-edges between $b_1$ and $b_3$ must be thin, one of
these supports must contain at least three output colors.
Thus, their disjointness requires at least five output
colors, contradicting that $|\op|=4$.

\subsection{Outline of the paper}
In \Cref{sec:prelims}, we introduce our model and derive the
intermediate problem $\Pi_{1.5}$ using round elimination.
In \Cref{sec:structural-properties}, we establish the structural
properties used in both lower-bound proofs.
In \Cref{sec:main-lower-bound}, we prove the impossibility of
$(2\Delta+1)\to(\Delta+1)$ color reduction in two rounds for $\Delta\geq4$.
In \Cref{sec:delta3}, we establish tight bounds for $\Delta=3$.
Finally, in \Cref{sec:general-upper-bound}, we show that two-rounds always beat iterating the best one-round algorithm by presenting a two-round $(2\Delta+1)\to(2\Delta-2)$ color-reduction algorithm.

\section{Color reduction algorithms and round elimination}\label{sec:prelims}
\subsection{The model and color reduction algorithms}
\label{ssec:color-reduction}
We work in a variant of the standard LOCAL model that has also been used (almost identically) in
lower bounds for the number of colors achievable by one-round algorithms
\cite{KW06,HKMS16,Maus23}. We use a synchronous message passing model, where the vertices of the input graph act as processors with unbounded computational power and the edges serve as communication links that allow the message size to be unbounded. The crucial difference between our model and the LOCAL model is that in our model of computation nodes are not equipped with unique identifiers. Instead, we are given a proper input coloring for symmetry-breaking information.  In order to refer to a vertex $v$, we will therefore use its color $\phi(v)$ and use the terms \emph{color} and \emph{node} interchangeably. 
Let $\mathcal{G}_{n,\Delta}$ denote a class of graphs with $n$ nodes and maximum degree $\Delta$.
At the beginning of computation, each node $v $ of a graph $G\in \mathcal{G}_{n,\Delta}$, is aware of the total number of nodes $n$, the maximum degree $\Delta$, and its own degree $deg(v)$. We write $[m]=\{1,…,m\}$.

An $m'$-to-$m$ color-reduction algorithm takes as input a properly
$m'$-colored graph and outputs a proper $m$-coloring. We use the notation $\ip$ to denote the input color palette and $\op$ to denote the target output color palette. That is, $\ip=[m']$ and $\op=[m].$

\subsection{Round elimination}

We use the standard round-elimination framework of \cite{Brandt19} for so-called locally checkable labeling problems (LCL problems).

\subparagraph{Locally checkable labeling problem.} A locally checkable labeling problem (LCL problem) $\Pi$ on graphs of maximum degree $\Delta$ is specified by a
finite output alphabet $\Sigma_\Pi$, an edge constraint $\mathcal{E}_\Pi$, and a node
constraint $\mathcal{N}_\Pi$. For an edge $e=\{u,v\}$, we write $u\half v$ and $v\half u$
for the two half-edges of $e$. An output labeling assigns a label from $\Sigma_\Pi$ to each half-edge. Such an output labeling is the solution to the LCL problem $\Pi$ if, for every edge $\{u,v\}$, the multiset
$\{o(u\half v),o(v\half u)\}$
belongs to $\mathcal{E}_\Pi$, and for every node $v$ with neighbors
$u_1,\ldots,u_d$, $d\leq \Delta$, the multiset $\{o(v\half u_1),\ldots,o(v\half u_d)\}$ belongs to $\mathcal{N}_\Pi$.

\medskip

We present the output problem of color reduction as a locally checkable labeling problem on half-edges.
For an edge $\{v,u\}$, we write $v \half u$ for the half-edge incident to $v$.
The output labels are the colors in $\op$. The edge constraint requires the two
endpoints of every edge to output distinct colors, and the node constraint
requires all half-edges incident to the same node to output the same color.

\begin{example}[$d$-coloring as LCL]
\label{example:colorReduction}
Formally, the $d$-coloring problem is the LCL\\
   $\Pi_0=(\Sigma_{\Pi_0},\mathcal{E}_{\Pi_0},\mathcal{N}_{\Pi_0})$, where
$\Sigma_{\Pi_0}=\op$, $\mathcal{E}_{\Pi_0} =
    \bigl\{
        \{c_1,c_2\}
        \mid
        c_1,c_2 \in \op,\ c_1\neq c_2
    \bigr\},$
and
$
    \mathcal{N}_{\Pi_0}
    =
    \bigl\{
        \{c_1,\ldots,c_d\}
        \mid
        d\leq \Delta,\ c_1,\ldots,c_d \in \op,\ c_1=\cdots=c_d
    \bigr\}.$
    We emphasize that the elements of $\mathcal{E}_{\Pi_0}$ and $\mathcal{N}_{\Pi_0}$ are multisets.
\end{example}

The following round elimination theorem by Brandt \cite{Brandt19} serves as the foundation for our lower-bound proof. By applying the round elimination operators in this theorem repeatedly for $k$-times, we arrive at a problem which can be solved $k$-rounds faster than the starting problem. Consequently, if we prove that the end problem can be solved in zero rounds without communication, this means the starting problem can be solved in $k$-rounds. Equivalently, proving that the end problem cannot be solved without communication proves that the starting problem requires at least $k$-rounds to solve.

\begin{theorem}[Theorem $1$, \cite{Brandt19} rephrased]\label{thm:brandt19} Consider an LCL problem $\Pi$ on the class $\mathcal{G}_{n,\Delta}$ with girth $2t+2$ for some $t\geq 0$. An algorithm $\mathcal{A}$ solves $\Pi$ in $t$ rounds if and only if there exists an algorithm $\mathcal{A}_1$ that solves $\overline{\mathcal{R}}(\mathcal{R}(\Pi))$ in $t-1$-rounds.
\end{theorem}
Formally, the operators of \Cref{thm:brandt19} are defined as follows: 

\begin{definition}\label{def:opR}
    $\mathcal{R}(\Pi)=(\Sigma_{\mathcal{R}(\Pi)},\mathcal{E}_{\mathcal{R}(\Pi)},\mathcal{N}_{\mathcal{R}(\Pi)})$ where:
\begin{itemize}
    \item $\Sigma_{\mathcal{R}(\Pi)}:= 2^{\Sigma_{\Pi}}\setminus \{\{\}\}$,
    \item $\mathcal{E}_{\mathcal{R}(\Pi)}:=\{\{Y_1,Y_2\}\mid Y_1,Y_2\in \Sigma_{\mathcal{R}(\Pi)},\forall~y_1\in Y_1,y_2\in Y_2,~\{y_1,y_2\}\in \mathcal{E}_{\Pi}\}$,
    
    \item $\mathcal{N}_{\mathcal{R}(\Pi)}:=\{\{Y_1,\dots, Y_i\}\mid i\leq \Delta,  \text{ for all }j\in [i],Y_j\in \Sigma_{\mathcal{R}(\Pi)}\textbf{ and }~\exists~y_j\in Y_j \text{ for all } j\in [i] ; \text{ such that }\{y_1,\dots, y_i\}\in \mathcal{N}_{\Pi}\}$. 
\end{itemize}
\end{definition}

\begin{definition}\label{def:opRbar}
     $\overline{\mathcal{R}}(\Pi)=(\Sigma_{\overline{\mathcal{R}}(\Pi)},\mathcal{E}_{\overline{\mathcal{R}}(\Pi)},\mathcal{N}_{\overline{\mathcal{R}}(\Pi)})$ as follows:
\begin{itemize}
    \item $\Sigma_{\overline{\mathcal{R}}(\Pi)}:= 2^{\Sigma_{\Pi}}\setminus \{\{\}\}$,
    
    \item $\mathcal{E}_{\overline{\mathcal{R}}(\Pi)}:=\{\{Y_1,Y_2\}\mid Y_1,~Y_2\in \Sigma_{\overline{\mathcal{R}}(\Pi)},~\exists~y_1\in Y_1,y_2\in Y_2\text{ such that }~\{y_1,y_2\}\in \mathcal{E}_{\Pi} \}$,
    
    \item $\mathcal{N}_{\overline{\mathcal{R}}(\Pi)}:=\{\{Y_1,\dots, Y_i\}\mid i\leq \Delta, Y_j\in \Sigma_{\overline{\mathcal{R}}(\Pi)}\text{ for all } j\in [i], \forall~y_j\in Y_j \text{ for all }j\in [i],~ \{y_1,\dots, y_i\}\in \mathcal{N}_{\Pi}\}$. 
\end{itemize}

\end{definition}

In both of these definitions, notice that the application of $\mathcal{R}$ (or $\overline{\mathcal{R}}$) to $\Pi$ increases the size of the set of output labels exponentially.

\medskip

Starting from $\Pi_0$, define $\Pi_{i+1}=\overline R(R(\Pi_i))$, 
and denote the intermediate problem $R(\Pi_i)$ by $\Pi_{i+1/2}$. Thus we obtain the sequence $\Pi_0,\Pi_{0.5},\Pi_1,\Pi_{1.5},\Pi_2,\ldots$.
The round-elimination theorem implies that if $\Pi_i$ is solvable in $t$
rounds, then $\Pi_{i+0.5}$ is solvable in $t-0.5$ rounds and $\Pi_{i+1}$
is solvable in $t-1$ rounds. In particular, a two-round algorithm for
$\Pi_0$ would imply a $0.5$-round algorithm for $\Pi_{1.5}$.

A $0.5$-round algorithm is best viewed as an edge-local algorithm: the output
on a half-edge $v\to u$ depends only on the input colors of $v$ and $u$.
This is the only property of the round-eliminated problems that we need in the
lower-bound proof. In \Cref{sec:lower-bound}, we consider the concrete problem $\Pi_{1.5}$ that occurs after applying $R$, $\overline{R}$, and $R$ to the $(\Delta+1)$-coloring LCL.

\subsection{The intermediate problem}\label{sec:lower-bound}

Throughout this section, we let $\ip=[m']$ denote the input color space and $\op=[\Delta+1]$ denote the output color space, where $m'\geq \Delta+1$.
We first derive the intermediate problem $\Pi_{1.5}$ for
arbitrary $m'$. Since a lower bound for $\Delta$-regular graphs immediately extends to the broader class of graphs with maximum degree $\Delta$, we consider our input graph class to be $\Delta$-regular. Let us now formulate the $(\Delta+1)$-coloring problem as an LCL problem $\Pi_0$ (special case of \cref{example:colorReduction}).

\begin{definition}\label{def:2delta1todelta1coloring} $\Pi_0=(\Sigma_{\Pi_0},\mathcal{E}_{\Pi_0},\mathcal{N}_{\Pi_0})$ where,
     \begin{itemize} 
    \item  $\Sigma_{\Pi_0}=\{1,\dots,\Delta+1\}=\op$,
    \item $\mathcal{E}_{\Pi_0}=\{\{c_1,c_2\}\mid c_1,c_2\in \Sigma_{\Pi_0} \text{~and~} c_1\neq c_2\}$, 
    \item $\mathcal{N}_{\Pi_0}=\{\{c_1,\dots, c_\Delta\}\mid c_1,\dots, c_\Delta\in \Sigma_{\Pi_0} \text{~and~} c_1=\dots=c_\Delta\}$. 
\end{itemize}
 \end{definition}

For contradiction, let us assume that there exists an algorithm that solves $\Pi_0$ in $2$-rounds. This means that after two steps of round elimination $\Pi_0\to \Pi_1\to \Pi_2$, we obtain the problem $\Pi_2$ which is $ 0$-round solvable.
The difficulty with using the $0$-round solvability of $\Pi_2$ comes from the size of its output space $\Sigma_{\Pi_2}$, which is roughly $2^{2^{2^{2^{\Delta+1}}}}$.

However, the $0$-round solvability of $\Pi_2$ also implies the $1$-round solvability of $\Pi_1$. An algorithm that solves $\Pi_1$ in $1$-round will use the $1$-hop neighborhood view of a node $v$ to compute an output for some half-edge $v\half u$.
Although the size of the output space of $\Pi_1$ is exponentially smaller than $\Pi_2$, to reach a contradiction one needs to consider this large number of $1$-hop neighborhoods for each half-edge. 

To overcome this difficulty, we use the intermediate problem $\Pi_{1.5}$ between $\Pi_1$ and $\Pi_2$. Formally we can derive the problem $\Pi_{1.5}$ as follows.

    
\begin{restatable}{lemma}{pihalf}\label{lem:PiHalf}
    The intermediate problem $\Pi_{1.5}:=(\Sigma_{\Pi_{1.5}},\mathcal{E}_{\Pi_{1.5}},\mathcal{N}_{\Pi_{1.5}})$ is specified as
 \begin{itemize}
      \item $\Sigma_{\Pi_{1.5}} =
    2^{\left(2^{\left(2^{\op}\setminus\{\{\}\}\right)}
    \setminus\{\{\}\}\right)}\setminus\{\{\}\}$,
    \item $\mathcal{E}_{\Pi_{1.5}}= \{\{Y_1,Y_2\} \subseteq_m  \Sigma_{\Pi_{1.5}} \mid (\forall C_1\in Y_1)(\forall C_2\in Y_2)( \exists s_1\in C_1)(\exists s_2\in C_2): s_1\cap s_2=\emptyset\}$,
    
    \item $\mathcal{N}_{\Pi_{1.5}}=\{\{Y_1,...,Y_{\Delta}\}\subseteq_m \Sigma_{\Pi_{1.5}} \mid(\exists C_1\in Y_1,\dots,C_\Delta\in Y_\Delta)
(\forall s_1\in C_1,\dots,s_\Delta\in C_\Delta):
\bigcap_{i=1}^{\Delta}s_i\neq\emptyset\}$, 
\end{itemize}

where ``$X \subseteq_m Y$'' means that $X$ is a multiset of elements of $Y$.

Moreover, given an input graph with $m'$-coloring, if $\Pi_{1.5}$ can be solved in $0.5$ rounds, then $ \Delta+1$-coloring can be solved in $2$ rounds.
\end{restatable}

Since proof of the \cref{lem:PiHalf} is fairly technical, we present it in  \cref{apen:missingproofs}.

In plain words, an output label of $\Pi_{1.5}$ is a \emph{family of non-empty collections of non-empty subsets of $\op$}.
The edge constraint enforces every collection in the output label $\outh[v][u]$ to contain at least one nonempty subset of $\op$ which is disjoint from a nonempty subset of $\op$ appearing in every collection in $\outh[u][v]$.
The node constraint requires that for any $\Delta$ edges $(\{v,u_1\},\{v,u_2\},\dots \{v,u_{\Delta}\})$ there exist collections $C_i \in \outh[v][u_i]$ for each $i \in [\Delta]$ such that for every choice of subsets $s_i \in C_i$, the subsets share a common element. i.e., ${\overset{\Delta}{\underset{i=1}{\cap}}}s_i\neq\emptyset$. For the ease of arguments, we formally define the notion of a \emph{witness tuple} that contains a collection from the output labels of every $\Delta$ incident edges to a node which together satisfies the node-constraint of $\Pi_{1.5}$.

\begin{definition}[Witness tuples]
Let $N(v)=(v\mid x_1,\dots,x_\Delta)$ be the $1$-hop 
neighborhood of a node with input color $v\in\ip$.
A \emph{witness tuple} associated with $N(v)$ is a 
$\Delta$-tuple $(C_1,\dots,C_\Delta)$ of collections of 
nonempty subsets of $\op$ such that 
$C_i\in\outh[v][x_i]$ for all $i\in[\Delta]$, and 
$(C_1,\dots,C_\Delta)$ satisfies the node constraint at $v$.
For clarity of arguments, we always order the collections in a witness 
tuple according to the order of the corresponding input 
colors in the neighborhood. This order is only for the purpose of representation, it does not say anything about the model.
\end{definition}

\begin{figure}[h]
\centering
\begin{tikzpicture}[
    scale=0.7,
    transform shape,
    every node/.style={font=\small},
    colorvertex/.style={
        circle, draw, thick,
        minimum size=8.5mm, inner sep=0pt
    },
    lab/.style={font=\small, inner sep=1pt}
]

\node[colorvertex, fill=blue!10] (v) at (0,0) {$v$};

\node[colorvertex, fill=gray!15] (x1) at (150:2.4) {$x_1$};
\node[colorvertex, fill=gray!15] (x2) at (95:2.4) {$x_2$};
\node[colorvertex, fill=gray!15] (x3) at (40:2.4) {$x_3$};
\node[colorvertex, fill=gray!15] (x4) at (-10:2.4) {$x_4$};

\draw[thick] (v) -- node[pos=0.48, right=2pt] {$C_1$} (x1);
\draw[thick] (v) -- node[pos=0.28, right=0pt] {$C_2$} (x2);
\draw[thick] (v) -- node[pos=0.20, right=2pt] {$C_3$} (x3);
\draw[thick] (v) -- node[pos=0.20, below right=2pt] {$C_4$} (x4);

\node at (0,-1.2) {$(C_1,C_2,C_3,C_4)$};

\node[anchor=west, align=left] at (4.2,1.0) {%
$\displaystyle C_1=\{\{1,2\},\{1,3\}\}$\\[2pt]
$\displaystyle C_2=\{\{1,2\},\{1\}\}$\\[2pt]
$\displaystyle C_3=\{\{1\}\}$\\[2pt]
$\displaystyle C_4=\{\{1,2,3,4\}\}$
};

\end{tikzpicture}
\caption{A witness tuple $(C_1,C_2,C_3,C_4)$ associated with the neighborhood
$N(v)=(v\mid x_1,x_2,x_3,x_4)$ when $\Delta=4$. The collections are ordered according to the order of the input colors in the neighborhood.}
\label{fig:witness-tuple-delta4}
\end{figure}
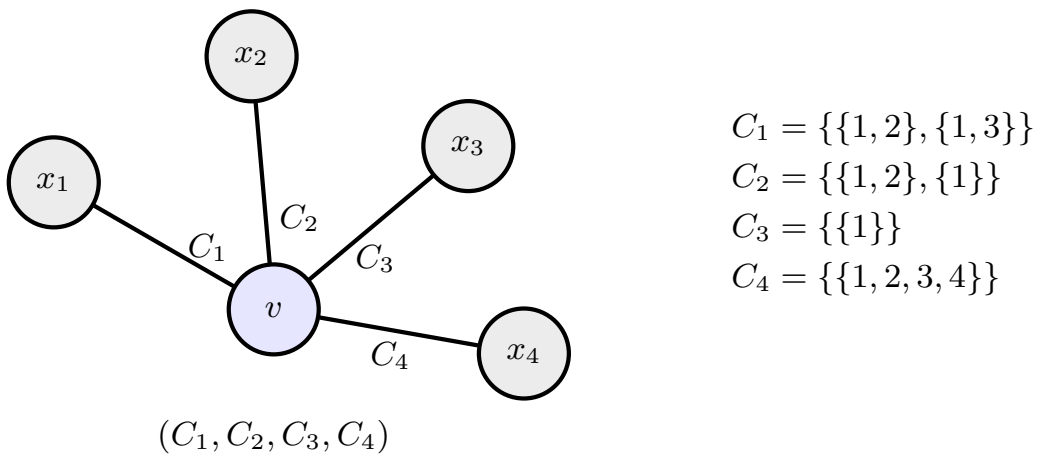

Although we have defined the problem $\Pi_{1.5}$ formally, finding structure in the labels is the real challenge. Instead of dealing with these nested set systems, we try to summarise these set of sets of sets into some set of colors in $\op$. In the next section we define these summaries in details.

\section{Finding structures in the nested labels}
\label{sec:structural-properties}
As mentioned before, we now define summaries of the output labels which are families of non-empty collections of non-empty subsets of $\op$. These summaries are not arbitrary. Since the entire goal of solving $\Pi_{1.5}$ is satisfying the node and edge constraint, our goal is to find structure of these output labels on every edge and on every node. For an output label assigned to a half edge $x\half y$ we collect all the colors that are present in every set of a collection in the label in a set called the \emph{support} of the half-edge. We take the common elements present in the supports of all possible incident edges to a node (color) in a set called the \emph{intersection} of a node (color). More, formally we define the following sets.

\begin{definition} For every $x,y \in \ip$, 

    \begin{itemize}
    \item $\Supp(x\half y)= \underset{C\in \outh[x][y]}{\bigcup}\insect C$, called the \emph{support of the half-edge $x \half y$},
        \item $\Int(x)=\underset{u  \in \ip\setminus \{x\}}{\bigcap} \Supp(x\half u)$, called the \emph{intersection of the color $x$}, and
      \item $\Int^{W}(z)= \underset{u\in W\setminus \{z\}}{\bigcap} \Supp(z\half u)$, called the intersection restricted to $W$, where $W  \subseteq \ip$ is a fixed subset and $z\in W$.
    \end{itemize}
\end{definition}

Intuitively, support of a half-edge consists of the colors reserved by an half-edge. The edge-constraint of $\Pi_{1.5}$ forces these supports of the opposite half-edges to be disjoint. 

\begin{lemma}[Disjoint opposite supports]\label{lem:gendisjointSupport}
    For any edge $\{b,b'\}$, the supports $\Supp(b\half b')$ and $\Supp(b'\half b)$ are disjoint.
\end{lemma}
\begin{proof}
By contradiction, let $a\in \Supp(b\half b')\cap \Supp(b'\half b)$. Then there are collections $C\in \outh[b][b']$ and $C'\in \outh[b'][b]$ such that $a\in \insect C$ and $a\in \insect C'$. This implies that, for all sets $u\in C$ and all sets $u'\in C'$, we have $a \in u\cap u'$. In particular $u\cap u'\neq \emptyset$, which violates the edge constraint for the edge $\{b,b'\}$.
\end{proof}

Since for any pair $\{x,y\}  \subset \ip$, the supports $\Supp(x \half y)$ and $\Supp(y \half x)$ are disjoint, the colors in the support of one half-edge are forbidden in the support of the other. This is captured by the following definition.

\begin{definition}[$a$-blockers]
    \label{def:ablocker}
    Let $x,y  \in \ip$ and $a \in \op$. If $a\in \Supp(y\half x)$ then $y$ is called an \emph{$a$-blocker} for $x$.
\end{definition}

Recall that the intersection of a color contains colors from the supports of its incident half-edges, consequently, the intersections are also disjoint.

\begin{lemma}[Disjoint intersections]\label{lem:genintBandintB'disjoint}
   For any $W  \subseteq \ip$ and $b,b' \in W$ with $b \neq b'$ we have that $\Int^W(b) \cap \Int^W(b') = \emptyset$.
\end{lemma}
\begin{proof}
    Suppose there exists $a \in \op$ such that $a\in \Int^W(b)\cap \Int^W(b') $. Then, by definition, $a\in \Supp(b\half b')$ and $a\in \Supp(b'\half b)$. However, this contradicts \cref{lem:gendisjointSupport}.
\end{proof}

When $|\ip|>|\op|$, since the intersections of every color $x\in \ip$ are pairwise disjoint, we cannot have $\Int(x)$ non-empty for every color. By the pigeonhole-principle at least $|\ip|-|\op|$ colors in $\ip$ must have empty intersection.
 
\begin{definition}
    $ \ip_{\emptyset}=\{x  \in \ip\mid \Int(x)=\emptyset\}$. 
\end{definition}
 These colors with empty intersection does not have any output color reserved for them. Although this seems to be a problem, these colors show many interesting structural properties that we show in \cref{sec:strucPropI0,sec:smallB1almostthick}.

\subsection{Normalisation of half-round algorithms solving $\Pi_{1.5}$ }

Recall that a $0.5$-round algorithm produces outputs for every half-edge only using the information about its endpoints. Due to the lack of information about its entire $1$-hop neighborhood, the algorithm produces exactly one valid output for every half-edge such that it is compatible with the node and edge constraints. Thus, if we have an output assignment for every half-edge that satisfies the edge and node constraints of $\Pi_{1.5}$, this solution can be hard-coded to obtain an algorithm that solves $\Pi_{1.5}$ in $0.5$ rounds. Thus, we will use the terms \emph{algorithms} and \emph{output assignments} interchangeably.

From \cref{lem:genintBandintB'disjoint}, if a color $a\in \Int(x)$ for a color $x\in \ip$, this implies that $a$ must be absent in $\Supp(y\half x)$ for all $y\in \ip\setminus \{x\}$. However, the absence of color $a$ in $\Int(x)$ does not imply $a\in \Supp(y\half x)$ for some $y\in \ip\setminus \{x\}$. Thus, when a color $x$ have $\Int(x)=\emptyset$, it may happen that there is some output color $a$, such that $x$ has no $a$-blocker. In \cref{sec:strucPropI0,sec:smallB1almostthick} we will show that the existence of $a$-blockers is useful for colors in $\ip_0$. Therefore, we show that for every $x\in \ip_{\emptyset}$ we can guarantee the existence of $a$-blockers for every $a\in \op$.

\begin{claim}\label{cl:genblockingAs}
   Suppose $\mathcal{A}$ is a $0.5$-round algorithm that solves $\Pi_{1.5}$ and let $x^*\in \ip$. If there exists a color $a^* \in \op$ such that for every $y  \in \ip\setminus \{x^*\}$ we have $a^*\notin \Supp(y\half x^*)$, then we can obtain an algorithm $\mathcal{A}'$ with output $o'$ that can be defined as follows:
   \begin{itemize}
       \item $o'(x^*\half y )\gets o(x^*\half y)\cup \{\{\{a^*\}\}\}$ for all $y\in \ip\setminus\{x^*\}$, and
       \item $o'(y\half z )\gets o(y\half z )$ for all $y\in \ip\setminus\{x^*\}$ and $z\in \ip \setminus \{y\}$.
   \end{itemize}
  In other words, if there exists no $a^*$-blocker for $x^*$, then we can add $a^*$ in $\Int(x^*)$.
\end{claim}

\begin{proof}
    Let $x^* \in \ip$ be such a color for which there exists a color $a^* \in \op$ such that for every $y  \in \ip\setminus \{x^*\}$ we have $a^*\notin \Supp(y\half x^*)$. Now for every $y\in \ip \setminus \{x^*\}$ let us define the assignment $o'(x^*\half y)= \outh[x^*][y]\cup \{\{\{a^*\}\}\}$. Since for every $y  \in \ip\setminus \{x^*\}$, $a^*\notin \Supp(y\half x^*)$, thus for every collection $C\in \outh[y][x^*]$ we have a set $s\in C$ with $s\cap \{a^*\}=\emptyset$. Therefore adding the collection $\{\{a^*\}\}$ to the output $\outh[x^*][y]$ for every $y\in \ip\setminus \{x^*\}$ does not violate the edge constraint on $\{x^*,y\}$.
    Since we do not change anything in the collections that witness the node constraint for every possible $1$-hop neighborhood of $x^*$, the node constraint for each neighborhood is also satisfied after the modification. Thus the new output assignment $o'$ for $\mathcal{A}'$ is a valid assignment.
\end{proof}

\begin{lemma}[Normal form]\label{lem:gennormalform}
    If there exists a $0.5$-round algorithm $\mathcal{A}$ that solves $\Pi_{1.5}$, then there exists a $0.5$-round algorithm $\mathcal{A}_{\mathrm{normal}}$ that solves $\Pi_{1.5}$ such that the following holds: for every $x  \in \ip_{\emptyset}$ and for every $a \in \op$, there exists a corresponding $y_a  \in \ip\setminus \{x\}$ such that $a\in \Supp(y_a\half x)$. Moreover, for $\mathcal{A}_{\mathrm{normal}}$ we have $|\ip_{\emptyset}|\ge |\ip|-|\op|$.
\end{lemma}

\begin{proof}
    Assume that $\mathcal{A}$ solves $\Pi_{1.5}$ in $0.5$-rounds.
    We prove the existence of $\mathcal{A}_{\mathrm{normal}}$ by construction. At every step of construction, the operators $\Int$ and $\Supp$ and the sets $\ip_{\emptyset}$ are defined with respect to the current algorithm. Now let us consider the $0.5$-round algorithm $\mathcal{A}$. If for every $x  \in \ip_{\emptyset}$ and for every $a \in \op$, there exists a corresponding $y_a  \in \ip\setminus \{x\}$ such that $a\in \Supp(y_a\half x)$, then we are done. 
    Suppose this is not the case. If there exists $x^*  \in \ip_{\emptyset}$ and a color $a^* \in \op$ such that for all $y \in \ip\setminus \{x^*\}$ we have $a^*\notin  \Supp(y\half x^*)$, then applying \cref{cl:genblockingAs} yields a new algorithm $\mathcal{A}'$ with output $o'$ such that $\{\{a^*\}\}\in o'(x^*\half y )$ for all $y \in \ip\setminus \{x^*\}$.
    This means that for the algorithm $\mathcal{A}'$, the color $x^*$ is no longer in $ \ip_{\emptyset}$, that is, the size of $\ip_{\emptyset}$ reduces exactly by one.
    We repeat the process until we have have a new algorithm that has the property that for all $x\in \ip_{\emptyset}$ and $a\in \op$ there exists a corresponding $y_a\in \ip\setminus \{x\}$ such that $a\in \Supp(y_a\half x)$.
    Thus the end algorithm is the required normal form $\mathcal{A}_{\mathrm{normal}}$.

    Since, for any two $b,b'\in \ip$ the $\Int(b)$ and $\Int(b')$ are disjoint at most $|\op|$ colors in $\ip$ can have nonempty intersection. Therefore at least $|\ip|-|\op|$ colors in $\ip$ has empty intersection. This completes the proof.
\end{proof}

By \cref{lem:gennormalform}, we have $|\ip_{\emptyset}|\geq |\ip|-|\op|=m'-\Delta-1$.
Throughout our arguments,  \textbf{we fix the subset $\ip_{0}$ of $ \ip_{\emptyset}$ such that $|\ip_{0}|=|\ip|-|\op|$. An edge $\{b,b'\}$ is called a $ \ip_{0}$-edge when both $b,b'  \in \ip_{0}$.}
\medskip

\begin{remark}
    By \cref{lem:gennormalform}, to prove the non-existence of any $0.5$-round algorithm $\mathcal{A}$ to solve $\Pi_{1.5}$, it suffices to prove the non-existence of a $0.5$-round algorithm $\mathcal{A}_{\mathrm{normal}}$ solving $\Pi_{1.5}$ where for each $x  \in \ip_{0}$ and for each $a \in \op$ there exists a color $y  \in \ip\setminus\{x\}$ such that $a\in \Supp(y\half x)$. Therefore, for contradiction, we assume that such an algorithm $\mathcal{A}_{\mathrm{normal}}$ exists.
\end{remark}

\subsection{Consequences of normalisation}
\label{sec:strucPropI0}
 Under the assumption that a $0.5$-round algorithm $\mathcal{A}_{\mathrm{normal}}$ solving $\Pi_{1.5}$ exists, the $\ip_0$-edges satisfy some structural properties. In order for the node constraint to hold at an $\ip_0$ color, the output of $\ip_0$-edges incident to it cannot contain collections that reserve too many colors. Intuitively, the more colors the collections reserve, higher the chances that a color has nonempty intersection. 

\begin{lemma}\label{lem:gensizeofCinB1}
Let $\{b,b'\}$ be a $ \ip_{0}$-edge. Then $|\insect{C}| \le 1$ for every $C \in \outh[b][b']$.
\end{lemma}

\begin{proof}
   By contradiction, suppose there exists a collection $C\in \outh[b][b']$ such that $|\insect C|\geq 2$. Without loss of generality we can assume $\insect C \supseteq \{a_{\Delta},a_{\Delta+1}\}$ where $a_{\Delta},a_{\Delta+1} \in \op$. By the edge constraint on $\{b,b'\}$, every collection $C'\in \outh[b'][b]$ must contain a subset of $\op$ disjoint from $\{a_{\Delta},a_{\Delta+1}\}$. 
   Indeed, since every set in $C$ contains both $a_{\Delta}$ and $a_{\Delta+1}$, the set witnessing the edge constraint in every collection $C'$ must avoid both $a_{\Delta}$ and $a_{\Delta+1}$.
   Moreover, this property has to be compatible with the node constraint at $b'$, for any 1-hop neighborhood of $b'$ containing $b$.

   Now, let $\{a_1,a_2,\dots,a_{\Delta-1}\} = \op\setminus \{a_{\Delta},a_{\Delta+1}\}$ and consider the 1-hop neighborhood $(b'\mid y_{a_1},\dots, y_{a_{\Delta-1}},b)$ of $b'$, where for each $a_i\in\op\setminus \{a_{\Delta},a_{\Delta+1}\}$, $y_{a_i}$ is an $a_i$-blocker for $b'$. Let $(C_1,\dots, C_{\Delta})$ be a witness tuple associated with this neighborhood of $b'$. 
   By \Cref{def:ablocker} of $a_i$-blockers, for every $i\in [\Delta-1]$ there exists a set $u_i\in C_i$ that does not contain $a_i$. Consequently, $u_1\cap u_2\cap \dots \cap u_{\Delta-1} \subseteq \{a_{\Delta},a_{\Delta+1}\}$.
However, the node constraint at $b'$ requires for all $u\in C_{\Delta}$ to have $( u_1\cap u_2\dots\cap u_{\Delta-1})\cap u\neq \emptyset$. That is, for all $u\in C_{\Delta}$ we have $u\cap\{a_{\Delta},a_{\Delta+1}\}\neq \emptyset$. This yields a contradiction since there exist a set $u^*\in C_{\Delta}$ that avoids both $a_{\Delta}$ and $a_{\Delta+1}$. That is, $u^*\cap \{a_{\Delta},a_{\Delta+1}\}= \emptyset$.
\end{proof}

The following \Cref{lem:toolfor233} is a combinatorial result that can be combined with \cref{lem:gensizeofCinB1} to obtain a key structural property of the outputs in \cref{lem:gen233} and \cref{lem:delta3ThinImplyCommonInt}. Informally, this lemma shows that the way to ensure a nonempty intersection regardless of which set is chosen from each collection is to have an element present in every set of every collection. When we take the intersection of a set $U$ of size $k$ with more than $k$ sets, all of these sets require to have one element from that set $U$.
We generalize this to a non-empty intersection of a set $U$ of size $k$ with more than $k$ arbitrarily chosen sets from collections of sets, with an additional restriction that sets in a collection cannot contain more than one element in common. 

\begin{lemma}\label{lem:toolfor233}
Let $S$ be a finite set and let $\emptyset \neq U\subseteq S$ with $|S|=m$ and $|U|=k$. Let $m\geq r\geq k\ge 1 $, and let $C_1,\ldots,C_r$ be $r$ collections of nonempty subsets of $S$ such that for each $i\in [r]$, $|\bigcap C_i|\leq 1$.
Suppose that every choice of $u_1\in C_1,\ldots,u_r\in C_r$ satisfies $U\cap u_1\cap\cdots\cap u_r\neq\emptyset$.
Then there exists an $a^\ast\in U$ such that $$\bigcap C_1=\bigcap C_2=\dots =\bigcap C_r=\{a^\ast\}.$$
Moreover, there exists a choice of sets $u_1'\in C_1,\ldots,u_r'\in C_r$ for which $U\cap u_1'\cap\cdots\cap u_r'=\{a^\ast\}$.    
\end{lemma}

\begin{proof}
Without loss of generality, let $S=\{a_1,a_2,\dots a_m\}$ and $U=\{a_1,a_2,\dots, a_k\}$. 
For each $i\in[r]$, let us define the sets $U_i:=U\cap\big(\bigcap C_i\big).$
Since $\left|\bigcap C_i\right|\le1$, we have $|U_i|\le 1$.

We claim that there exists an $a^\ast\in U$ such that  $U_1=\cdots=U_r=\{a^\ast\}$. For contradiction, suppose not. That is, $U_1\cap U_2\cap \dots \cap U_r=\emptyset$. Thus for each $i\in[k]$, there exists an $j \in [r]$, such that $a_i \notin U_j$, otherwise $U_1\cap U_2\cap \dots \cap U_r\neq \emptyset$.

Let us consider the bipartite graph $G = (U \cup X,E)$ with parts $U$ and $X=\{U_1,\dots,U_r\}$, and $\{a_i,U_j\} \in E$ if and only if $a_i \notin U_j$. Since $|U_j| \leq 1$ for all $j \in [r]$, we have that $|U\setminus U_j|\ge k-1$. Consequently, the degree of each vertex in $X$ is at least $k-1$.
Also, the degree of every vertex in  $U$ is at least $1$. Thus, for any subset $U'\subseteq U$, if $|U'|=1$ then $|N(U')| \ge 1$ and if $|U'|\ge 2$ then $N(U')=X$, hence $|N(U')|=r$.
In particular, for every nonempty subset $U'\subseteq U$, we have that $|N(U')| \geq |U'|$. Thus, by Hall's theorem, there exists a matching $M \subseteq E$ in $G$ that saturates $U$. Let $M = \{\{a_i,U_{\sigma(i)}\} \mid i \in [k]\}$. In other words, we let $\sigma(i)$ denote the index of the vertex in $X$ matched to $a_i$ by $M$. It follows that $a_i\notin U_{\sigma(i)}$. As, by definition, $U_{\sigma(i)} = U \cap \left(\bigcap C_{\sigma(i)}\right)$ and $a_{i} \in U$, we have that $a_{i} \notin \bigcap C_{\sigma(i)}$.
Hence, for every $i \in [k]$ there exists $u_{\sigma(i)}\in C_{\sigma(i)}$ such that $a_i\notin u_{\sigma(i)}$.
Since every element of $U$ is excluded from at least one of the sets $u_{\sigma(1)},\ldots,u_{\sigma(k)}$, it follows that 
$$U\cap u_{\sigma(1)}\cap\dots\cap u_{\sigma(k)}=\emptyset,$$
contradicting the hypothesis of \Cref{lem:toolfor233}. Therefore, $U_1=\cdots=U_r=\{a^\ast\}$ for some $a^\ast\in U$, that is $$\bigcap C_1=\bigcap C_2=\dots =\bigcap C_r=\{a^\ast\}.$$

Next we prove the second part of the lemma. Without loss of generality, let $a^*=a_k$. Since for every $i\in[r]$ we have
$\insect C_i=\{a^*\}$, therefore for each
$i\in [k-1]$, there exists a set $u_i'\in C_i$ such that
$a_i\notin u_i'$. Otherwise, it contradicts our assumption that for each $i\in[r]$, $|\insect C_i|\le 1$. Observe that $U\cap u_1'\cap\dots \cap u_{k-1}'=\{a^*\}$.
For each remaining $i\in[r]\setminus[k-1]$, choose
an arbitrary set $u_i'\in C_i$.
This yields $U\cap u_1'\cap \dots\cap u_r'=\{a^*\}$ completing the proof
\end{proof}

\section{Theorem~\ref{thm:main}: \texorpdfstring{No $2\Delta+1\to \Delta+1$}{} color reduction in two rounds}
\label{sec:main-lower-bound}
In this section, we prove our first impossibility result,
which rules out the existence of a two-round algorithm that
computes a proper $(\Delta+1)$-coloring given a proper
$(2\Delta+1)$-coloring on graphs of maximum degree $\Delta\geq4$. As mentioned earlier, we prove this by contradiction. By assuming the two-round solvability of $\Pi_0$ (\cref{def:2delta1todelta1coloring}) given a proper $(2\Delta+1)$-coloring, we obtain the half-round solvability of $\Pi_{1.5}$ by \cref{lem:PiHalf}.
Throughout this section, we therefore fix the input color space $\ip=[2\Delta+1]$.
By \cref{lem:gennormalform}, it suffices to consider a normalised half-round algorithm
$\mathcal{A}_{\mathrm{normal}}$ solving $\Pi_{1.5}$.
Recall that, by our choice of $\ip_0$, we have
$|\ip_0|=|\ip|-|\op|=\Delta$.
Building on the consequences of normalisation established
in the previous section, we derive further structural
properties of the outputs of $\mathcal{A}_{\mathrm{normal}}$
and use them to arrive at a contradiction.

\subsection{Structural properties of the witness tuples }

We first show how the sizes of sets contained in
collections restrict the structure of witness tuples.
Together with the edge constraint, this yields further restrictions to the half-edges incident to colors in $\ip_0$ when their intersection restricted to $\ip_0$ is small. Based on these properties,
we then provide an upper bound on the number of colors in
$\ip_0$ whose restricted intersections are small.

\subsubsection{Thick and thin collections in witness tuples}

Using \cref{lem:toolfor233}, we show that if a collection
in a witness tuple contains a sufficiently small set,
then, under suitable conditions, the remaining collections
in the witness tuple are forced to reserve a common output
color in order to satisfy the node constraint.
To formalise this, we introduce the notions of \emph{thick}
and \emph{thin} collections and half-edges.

\begin{definition}[Thick and thin collections and half-edges] \label{def:thin} A collection $C$ is thick if the size of every set $u\in C$ is at least $\Delta-1$. Otherwise, the collection is thin. A half-edge $x\half y$ is called thin if every collection $C\in \outh[x][y]$ is thin. 
\end{definition}

In a way a thick collection in an output label reserves many colors for that half-edge. Thus, in order to satisfy the edge-constraint, the two half-edges of an edge cannot contain a thick collection simultaneously.

\begin{lemma}\label{lem:gennotThickonBoth}
Let $\{x,y\}$ be an edge where $x,y  \in \ip$. Then the outputs $\outh[x][y]$ and $\outh[y][x]$ cannot both contain a thick collection. 
\end{lemma}
\begin{proof}
    Suppose, for contradiction, that there are collections $C\in \outh[x][y]$ and $C'\in \outh[y][x]$ such that both $C$ and $C'$ are thick, that is, every set contained in $C$ and $C'$ is of size at least $\Delta-1$. 
    Since $|\op|=\Delta+1$ and $\Delta \geq 4$, we have that $u\cap u'\neq \emptyset $ for every $ u\in C$ and $u'\in C'$. However, this violates the edge constraint at $\{x,y\}$.
\end{proof}

\begin{remark}
     \cref{lem:gennotThickonBoth} implies that, if $\outh[x][y]$ contains a thick collection, then every collection in $\outh[y][x]$ must contain a set of size at most $2$.
\end{remark}
\begin{lemma}[One thin collection aligns the remaining collections]\label{lem:gen233}
  Let $(C_1,\dots,C_\Delta)$ be a witness tuple associated with
the neighborhood $(b\mid x_1,\dots,x_{\Delta-1},y_a)$, where
$b,x_1,\dots,x_{\Delta-1}\in\ip_0$ and $y_a\in\ip$ is an
$a$-blocker for $b$, for some $a\in\op$
(\Cref{def:ablocker}).
If for an $i\in[\Delta-1]$ the collection $C_i$ is thin (\Cref{def:thin}), then there exists an output color $a'\in\op\setminus\{a\}$ such that $\insect C_j=\{a'\}$ for every $j\in[\Delta-1]\setminus\{i\}.$

\end{lemma}

\begin{proof}
Without loss of generality, assume that $i=1$. That is, $C_1$ is thin, hence there is a  set $U\in C_1$ with $|U|\le \Delta-2$. 
Our goal is to show that there exists an $a' \in \op\setminus \{a\}$ such that $\insect C_2=\dots \insect C_{\Delta-1}=\{a'\}.$

Since $|U|\le \Delta-2$, without loss of generality let $U \subseteq \{a_1,a_2,\dots, a_{\Delta-2}\}\subset \op$. Observe that, for every $i\in \{2,\dots,\Delta-1\}$, the pair $\{b,x_i\}$ is a $ \ip_{0}$-edge  by assumption that both $b$ and $x_i$ are in $  \ip_{0}$. Therefore, for every $i\in \{2,\dots,\Delta-1\}$, \cref{lem:gensizeofCinB1} implies that $|\insect C_i|\leq 1$.
Also, by the node constraint at $b$, for every choice of $u_2\in C_2,\dots,u_{\Delta-1}\in C_{\Delta-1}$, we have $U\cap u_2\dots \cap u_{\Delta-1} \neq\emptyset$. Therefore, \cref{lem:toolfor233} yields that $\insect C_2=\dots=\insect C_{\Delta-1}=\{a'\}$ for some $a'\in U$. Moreover, again by \cref{lem:toolfor233}, for each $i\in\{2,\dots, \Delta-1\}$, there exists a set $u_i'\in C_i$ such that $U\cap u_2'\dots \cap u_{\Delta-1}'=\{a'\}$. Since $C_\Delta\in \outh[b][y_a]$, there exists a set $u_{\Delta}\in C_{\Delta}$ such that $u_{\Delta} \subseteq \op\setminus \{a\}$. Therefore, by the node constraint at $b$ we have $U\cap u_2'\cap \dots \cap u_{\Delta-1}'\cap (\op\setminus \{a\})\neq \emptyset$. This implies that $a' \in \op\setminus \{a\}$.
\end{proof}

\subsubsection{Unique thin \texorpdfstring{$ \ip_{0}$}{}-half-edge for small \texorpdfstring{$ \ip_{0}$}--nodes}\label{sec:smallB1almostthick}

For any color $x\in \ip_0$, although $\Int(x)$ is empty, when we take the intersection of $x$ restricted to $\ip_0$ then $\Int^{\ip_0}(x)$ may not be empty. If we have such an $x\in \ip_0$ for which $\Int^{\ip_0}(x)\ne \emptyset$ then this restricted intersection can contain at least one and at most $|\op|$ colors. Intuitively, when $\Int^{\ip_0}(x)\ne \emptyset$, then $x$ can recolor itself with a color in $\Int^{\ip_0}(x)$ when the neighborhood of $x$ contains colors only from $\ip_0$. Thus, when $|\Int^{\ip_0}(x)|$ contains many colors, it gives more flexibility to $x$ when its surrounded by colors in $\ip_0$ in the one-hop neighborhood. We categorise the colors in $\ip_0$ as \emph{small} and \emph{large} depending on how many colors are there in its intersection restricted to $\ip_0$.


\begin{definition}\label{def:gensmalllarge}
    A color $b  \in \ip_{0}$ is \emph{small} if $|\Int^{  \ip_{0}}(b)|\le 1$, otherwise it is \emph{large}.
\end{definition}

We find that when a color $b\in \ip_0$ is small the output labels attain a special structure. If $b\in \ip_0$ is small, then exactly one of the $\ip_0$-half-edges incident to it is thin, that is, all the collections contained in its output label is thin. We now formalise this property.

\begin{lemma}[Unique incident thin $  \ip_{0}$-half-edge]
\label{lem:gensmallIntersectionAlmostThick}
   Let $b\in\ip_0$ be a small color with $\Int^{\ip_0}(b)\subseteq \{a\}$ for some $a\in \op$, and let $\ip_0\setminus\{b\}=\{b_1,\dots,b_{\Delta-1}\}$.
    Then there is a unique $i\in[\Delta-1]$ such that $b\half b_i$ is thin.
    Moreover, there exists an $a$-blocker $y_a\in\ip$ for $b$ such that, in every witness tuple $(C_1,\dots,C_\Delta)$ associated with the neighborhood $(b\mid b_1,\dots,b_{\Delta-1},y_a)$, the only thin collection among $C_1,\dots,C_{\Delta-1}$ is $C_i$.
\end{lemma}

The proof of \Cref{lem:gensmallIntersectionAlmostThick} is carried out by establishing the following claims.

\begin{claim}[At most one can be thin]
    \label{cl:genatmostOneThinCollection}
    If $b \in \ip_{0}$ is small with $\Int^{\ip_0}(b)\subseteq \{a\}$ for some $a\in \op$ and let $b,b_1,\dots,b_{\Delta-1}$ be distinct colors in $\ip_0$. Then there exists an $a$-blocker $y_a  \in \ip$ for $b$, such that in every witness tuple $(C_1,\dots,C_{\Delta})$ associated with the neighborhood $(b\mid b_1,\dots,b_{\Delta-1},y_a)$, at most one of the collections $C_1,\dots C_{\Delta-1}$ is thin. Moreover, there is at most one $b'\in \ip_0\setminus \{b\}$ for which the half-edge $b\half b'$ is thin.
\end{claim}

\begin{proof}
Consider the neighborhood $b\mid b_1,\dots ,b_{\Delta-1},y_a)$ and an arbitrary witness tuple $(C_1,\dots,C_{\Delta})$ associated with it.
Since $C_\Delta\in \outh[b][y_a]$ and $y_a$ is an $a$-blocker, there exists a set $u\in C_{\Delta}$ such that $u \subseteq \op\setminus\{a\}$.

For contradiction, without loss of generality we may assume that both $C_1$ and $C_2$ are thin. By applying \cref{lem:gen233} twice, there exist $a', a'' \in \op\setminus \{a\}$, such that for each $i\in [\Delta-1]\setminus \{1\}$, $\insect{C_i}=\{a'\}$ and for each $j\in [\Delta-1]\setminus \{2\}$, $\insect{C_j}=\{a''\}$.
As $\Delta \geq 4$, we have $a'=a''$ and thus for each $i\in [\Delta-1]$, we have $\insect{C_i}=\{a'\}$.
It follows, that $a'\in \Int^{  \ip_{0}}(b)$. Since $a' \in \op\setminus \{a\}$, it contradicts our assumption that  $ \Int^{  \ip_{0}}(b)\subseteq\{a\}$.

To prove the next part of the claim, without loss of generality, let us assume that both $b\half b_1$ and $b\half b_2$ are thin. This yields that both $C_1\in \outh[b][b_1]$ and $C_2\in \outh[b][b_2]$ are thin. This contradicts that at most one of $C_1$ and $C_2$ can be thin. Thus,there can be at most one $b'\in \ip_0\setminus\{b\}$ for which $b\half b'$ is thin.
\end{proof}

\begin{claim}[Exactly one incident thin $ \ip_{0}$ half-edge]
    \label{lem:genexactlyOneThinEdge}
    If $b  \in \ip_{0}$ is small, there is exactly one $b'  \in \ip_{0}\setminus \{b\}$ such that the half-edge $b \half b'$ is thin, i.e., $\outh[b][b']$ only contains thin collections.
\end{claim}

\begin{proof}
   By \cref{cl:genatmostOneThinCollection}, there is at most
    one thin $\ip_0$-half-edge incident on $b$.
    Hence, it suffices to show that there is at least one.

    For contradiction, suppose that $b\half x$ is thick for
    every $x\in\ip_0\setminus\{b\}$.
    By \cref{lem:gennotThickonBoth}, every opposite
    half-edge $x\half b$ is thin.
 We first show that there is exactly one small color in
    $\ip_0\setminus\{b\}$.
    Suppose that there are two distinct small colors
    $x,y\in\ip_0\setminus\{b\}$.
    Since both $x\half b$ and $y\half b$ are thin,
    by \cref{cl:genatmostOneThinCollection}, both
    $x\half y$ and $y\half x$ must be thick,
    contradicting \cref{lem:gennotThickonBoth}.
    On the other hand, if all $\Delta-1$ colors in
    $\ip_0\setminus\{b\}$ were large, then by the pairwise
    disjointness of their intersections
    (\cref{lem:genintBandintB'disjoint}), we would have $ 2(\Delta-1)\leq |\op|=\Delta+1,$    which is impossible for $\Delta\geq 4$.

    Let $b'$ be the unique small color in
    $\ip_0\setminus\{b\}$, and let $\{b_1,\dots,b_{\Delta-2}\}$ be the set of large colors in $\ip_0\setminus \{b\}$.
    By the definition of large colors and
    \cref{lem:genintBandintB'disjoint}, we have $ \left|\op\setminus
        \bigcup_{i\in[\Delta-2]}\Int^{\ip_0}(b_i)\right|
        \leq \Delta+1-2(\Delta-2)
        =5-\Delta\leq 1.$
  
    Hence, there exists a color $a\in\op$ such that $ \op\setminus
        \bigcup_{i\in[\Delta-2]}\Int^{\ip_0}(b_i)
        \subseteq \{a\}.$
    By the normal form, there exists an $a$-blocker $y_a$
    for $b'$. Consider a witness tuple
    $(C_1,\dots,C_\Delta)$ associated with the neighborhood
    $(b'\mid b,b_1,\dots,b_{\Delta-2},y_a)$.
    Since $b'\half b$ is thin, so is $C_1$.
    By \cref{lem:gen233}, there exists a color
    $a'\in\op\setminus\{a\}$ such that $ \bigcap C_2=\dots=\bigcap C_{\Delta-1}=\{a'\}.$
    In particular, for every $i\in[\Delta-2]$, we have $ a'\in\Supp(b'\half b_i).$
    Since $\Int^{\ip_0}(b_i)\subseteq\Supp(b_i\half b')$ and the supports of opposite half-edges are disjoint (\cref{lem:gendisjointSupport}), we obtain $a'\notin\Int^{\ip_0}(b_i)$ for every $i\in[\Delta-2]$. Consequently, $ a'\in\op\setminus
        \bigcup_{i\in[\Delta-2]}\Int^{\ip_0}(b_i)
        \subseteq\{a\},$ contradicting that $a'\neq a$.
\end{proof}

\begin{proof}[Proof of \cref{lem:gensmallIntersectionAlmostThick}] \cref{lem:genexactlyOneThinEdge} proves the first part of the Lemma statement. Now we show the next part. By \cref{cl:genatmostOneThinCollection}, in the witness tuple $(C_1,\dots,C_{\Delta})$ associated with the neighborhood $(b\mid b_1,\dots,b_{\Delta-1},y_a)$, at most one of $C_1,\dots C_{\Delta-1}$ is thin. If none of $C_1,\dots C_{\Delta-1}$ are thin, then the half-edge $b\half b'$ is thick for every $b'\in \ip_0\setminus \{b\}$. This contradicts \cref{lem:genexactlyOneThinEdge}.
Hence, exactly one of $C_1,\dots,C_{\Delta-1}$ is thin.

Now assume that, for some $i\in [\Delta-1]$, the unique thin collection in the witness tuple is $C_i\in \outh[b][b_i]$.
By \cref{lem:genexactlyOneThinEdge}, there is exactly one
thin $\ip_0$-half-edge incident on $b$.
If $b\half b_j$ is the unique thin half-edge incident on $b$ for some $j\in [\Delta-1]\setminus\{i\}$, then $C_j\in \outh[b][b_j]$ is also a thin collection in the witness tuple.
This is a contradiction to the uniqueness of $C_i$. 
Therefore, if $C_i$ is the only thin collection in the witness tuple, then $b\half b_i$ is the only thin half-edge incident on $b$.
\end{proof}

\subsubsection{Bounds on the number of small colors in \texorpdfstring{$ \ip_{0}$}{}}

As mentioned in \cref{sec:smallB1almostthick}, if there is a color $a\in \Int^{\ip_0}(x)$, then $x$ can recolor itself with $a$ in the first round if all the neighbors of $x$ are in $\ip_0$. However, recall that $|\ip_0|=\Delta$. So, if a node in $x\in \ip_0$ is small with $\Int^{\ip_0}(x)\subseteq \{a\}$ and out of its $\Delta$ neighbors only $\Delta-1$ neighbors are in $\ip_0$ with the remaining one neighbor blocking the color $a$, then $x$ cannot freely recolor itself with $a$ after the first round. Thus, the number of small colors plays an important role in a two-round algorithm. In this section, we will show that $\ip_0$ cannot contain too many small colors.

\begin{lemma}[Bound on the number of small colors]\label{lem:genatmost3small}
    For all $\Delta\ge 4$, the number of small colors in $ \ip_{0}$ is at least two and at most three. In other words, the number of large colors in $ \ip_{0}$ is at least $\Delta-3$ and at most $\Delta-2$ .
\end{lemma}

\begin{proof}
Let $S \subseteq \ip_0$ be the set of small colors in $\ip_0$.
First we show that $|S|\ge 2$. Suppose not and $|S|\le 1$. Then at least $\Delta-1$ colors in $\ip_0$ are large. Recall that for any two colors $b,b'\in \ip_0$, $\Int^{ \ip_{0}}(b)$ and $\Int^{ \ip_{0}}(b')$ are disjoint and for any large color $b\in \ip_0$, $\Int^{ \ip_{0}}(b)$ contains at least two colors. This yields that $2(\Delta-1)\leq \Delta+1$. This is not true for $\Delta\ge 4$. Thus giving $|S|\ge 2$.

Next, we show that $|S|\le 3$. Let $b,b'\in S$. By \cref{lem:gennotThickonBoth}, at least one of the opposite half-edges $b\half b'$ and $b'\half b$ must be thin. Thus, there are at least $\binom{|S|}{2}$ thin half-edges between colors in $S$.
However, by \cref{cl:genatmostOneThinCollection}, each color in $S$ has at most one thin $\ip_0$-half-edge incident on it. Hence, each color in $S$ can contribute at most one thin half-edge to all the thin half-edges among them. Thus, there are at most $|S|$ thin half-edges between colors in $S$.
Consequently, $\binom{|S|}{2} \le |S|$. 
This holds if and only if  $|S| \le 3$.

Since $|I_0|=\Delta$, the number of large colors in $\ip_0$ is at least
$\Delta-3$ and at most $\Delta-2$.
\end{proof}

When $\Delta\ge6 $, the \cref{lem:genatmost3small} is useful in further narrowing down the number of small colors in $\ip_0$.

\begin{lemma}[Exactly three small colors for $\Delta\ge 6$]\label{lem:genDelta67exactly3small}
    When $\Delta\ge6$, $ \ip_{0}$ contains exactly three small colors.
\end{lemma}
\begin{proof}
   For contradiction, suppose $\ip_0$ does not contain three small colors. Then by \cref{lem:genatmost3small}, $ \ip_{0}$ contains exactly two small colors. By \cref{lem:genintBandintB'disjoint}, for any two colors $b,b'\in \ip_0$, $\Int^{ \ip_{0}}(b)$ and $\Int^{ \ip_{0}}(b')$ are disjoint and by the definition for any large color $b\in \ip_0$, $\Int^{ \ip_{0}}(b)$ contains at least two colors. This implies that $2(\Delta-2)\le \Delta+1$. This is true only for $\Delta\le 5$.
\end{proof}

\subsection{Impossibility for \texorpdfstring{$\Delta\ge 8$}{}}

\begin{theorem}\label{thm:genDelta8}
    There exists no $0.5$-round algorithm $\mathcal{A}_{\mathrm{normal}}$ that for all $\Delta\ge 8$, and for all $(2\Delta+1)$-input coloring solves $\Pi_{1.5}$.
\end{theorem}
\begin{proof}
Suppose there exists such an algorithm $\mathcal{A}_{\mathrm{normal}}$. By \cref{lem:genDelta67exactly3small}, $ \ip_{0}$ contains exactly three small colors. That is, $| \ip_{0}|-3=\Delta-3$ colors in $ \ip_{0}$ are large. By \cref{lem:genintBandintB'disjoint}, for any two colors in $b,b'\in \ip_{0}$, $\Int^{ \ip_{0}}(b)$ and $\Int^{ \ip_{0}}(b')$ are disjoint. Since $\Int^{ \ip_{0}}(b)$ of a large color $b$ contains at least two colors, this implies $2(\Delta-3)\le \Delta+1$. This is not true for $\Delta\ge 8$. Therefore, no such algorithm exists.
\end{proof}

\subsection{Impossibility for \texorpdfstring{$4 \le \Delta\le 7$}{}}

When $4\le \Delta \le 7$, \cref{,lem:genatmost3small,lem:genDelta67exactly3small} yield that number of small colors in $\ip_0$ lies between two and three. More precisely, when $\Delta=6$ and $7$, $\ip_0$ has exactly three small colors and when $\Delta=4$ and $5$, $\ip_0$ has either two or three small colors.
Recall from \cref{lem:gensmallIntersectionAlmostThick} that every small color in $\ip_0$ has a unique incident thin $\ip_0$-half-edge. We show that when exactly three colors in $\ip_0$ are small, the unique thin half-edges incident on these small colors exhibit a particular cyclic structure. We formally state this property in the following lemma.

\begin{lemma}[Cyclicity of thin half-edges of small colors]\label{lem:genThinDirectionDelta67}
Suppose $\ip_0$ contains exactly three small colors.
    Then these colors can be enumerated as $b_1,b_2,b_3$
    such that the unique thin $\ip_0$-half-edges incident
    on $b_1,b_2,b_3$ are $b_1\half b_2$, $b_2\half b_3$,
    and $b_3\half b_1$, respectively.
\end{lemma}

    \begin{proof}
       Let $S\subseteq\ip_0$ be the set of three small colors.
    By \cref{lem:gensmallIntersectionAlmostThick},
    each color in $S$ has exactly one incident thin
    $\ip_0$-half-edge. Hence, there are exactly three
    thin $\ip_0$-half-edges incident on colors in $S$.
    By \cref{lem:gennotThickonBoth}, for every pair of distinct colors $b,b'\in S$, at least one of the opposite half-edges $b\half b'$ and $b'\half b$ is thin.
    Since there are $\binom{3}{2}=3$ such pairs, all three thin half-edges must be between colors in $S$, with exactly one thin half-edge per pair.

    Now let us enumerate the colors in $S$ as $b_1,b_2,b_3$
    such that $b_1\half b_2$ is thin. Since there is exactly one thin half-edge between $b_1$ and $b_2$, the half-edge $b_2\half b_1$ cannot be thin. Thus the unique thin
    $\ip_0$-half-edge incident on $b_2$ must be
    $b_2\half b_3$. Similarly, since $b_3\half b_2$
    cannot be thin and the unique thin $\ip_0$-half-edge
    incident on $b_3$ must be $b_3\half b_1$.
\end{proof}

\subsubsection{Impossibility for \texorpdfstring{$\Delta=7$}{}}
\begin{theorem}\label{thm:Delta7}
    For $\Delta=7$, there exists no $0.5$-round algorithm $\mathcal{A}_{\mathrm{normal}}$ that for all $15$-input coloring solves $\Pi_{1.5}$. 
\end{theorem}

\begin{proof}
    Suppose, for contradiction, that such an algorithm exists.
    By \cref{lem:genDelta67exactly3small}, exactly three colors
    in $\ip_0$ are small. Without loss of generality, let
    $b_1,b_2,b_3$ be the small colors and $b_4,\dots,b_7$
    be the large colors in $\ip_0$.
 Since $|\Int^{\ip_0}(b_i)|\geq 2$ for every
    $i\in\{4,5,6,7\}$, and these intersections are pairwise
    disjoint by \cref{lem:genintBandintB'disjoint}, we have $8\le|\bigcup_{i=4}^{7}\Int^{\ip_0}(b_i)|$. However, $|\op|=8$ and therefore $\bigcup_{i=4}^{7}\Int^{\ip_0}(b_i)$ covers $\op$.

    By \cref{lem:genThinDirectionDelta67}, we may assume
    that $b_1\half b_2$ is the unique thin $\ip_0$-half-edge
    incident on $b_1$.
    By \cref{lem:gensmallIntersectionAlmostThick}, there exists
    a color $a\in\op$ and an $a$-blocker $y_a$ for $b_1$
    such that, in every witness tuple
    $(C_1,\dots,C_{7})$ associated with the neighborhood $(b_1\mid b_2,b_3,\dots,b_7,y_a),$ the unique thin collection among $C_1,\dots,C_{6}$ is $C_1$.

    Since $C_1$ is thin, \cref{lem:gen233} yields that $\insect C_2=\dots=\insect C_6=\{a'\}$ for some
    $a'\in\op\setminus\{a\}$.
    However, $\bigcup_{i=4}^{7}\Int^{\ip_0}(b_i)$ covers $\op$ and therefore, there exists an $i\in\{4,5,6,7\}$
    such that $a'\in\Int^{\ip_0}(b_i)$.
   This contradicts \cref{lem:gendisjointSupport}, that is, the disjointness of the supports on the opposite half-edges of $\{b_1,b_i\}$.
\end{proof}

\subsubsection{Impossibility for \texorpdfstring{$\Delta=6$}{}}

\begin{theorem}\label{thm:Delta6}
    For $\Delta=6$, there exists no $0.5$-round algorithm $\mathcal{A}_{\mathrm{normal}}$ that for all $13$-input coloring solves $\Pi_{1.5}$. 
\end{theorem}
\begin{proof}
    Suppose, for contradiction, that such an algorithm exists.
    By \cref{lem:genDelta67exactly3small}, exactly three colors
    in $\ip_0$ are small. Without loss of generality, let
    $b_1,b_2,b_3$ be the small colors and $b_4,b_5,b_6$
    be the large colors in $\ip_0$.

    Since $|\Int^{\ip_0}(b_i)|\geq 2$ for every
    $i\in\{4,5,6\}$, and the intersections are pairwise
    disjoint by \cref{lem:genintBandintB'disjoint}, we have $\left|\bigcup_{i=4}^{6}\Int^{\ip_0}(b_i)\right|
        \geq 6.$
    As $|\op|=7$, there exists a color $a\in\op$ such that $ \op\setminus\{a\}
        \subseteq \bigcup_{i=4}^{6}\Int^{\ip_0}(b_i).$
 
    Again, by pairwise disjointness of the intersections,
    at most one small color can have a nonempty intersection.
    Hence, we may assume that $\Int^{\ip_0}(b_1)=\emptyset$.
By \cref{lem:genThinDirectionDelta67}, we may further
    assume that $b_1\half b_2$ is the unique thin
    $\ip_0$-half-edge incident on $b_1$.

    Consider an $a$-blocker $y_a$ for $b_1$ and a witness
    tuple $(C_1,\dots,C_{6})$ associated with the
    neighborhood $(b_1\mid b_2,\dots,b_6,y_a).$
    Since $\Int^{\ip_0}(b_1)\subset \{a\}$, by \cref{lem:gensmallIntersectionAlmostThick}, $C_1$ is the only
    thin collection among $C_1,\dots,C_5$.
By \cref{lem:gen233}, there exists a color $a'\in\op\setminus\{a\}$ such that $\insect C_2=\dots=\insect C_5=\{a'\}.$
    Since $a'\in \op\setminus \{a\}$, there exists an
    $i\in\{4,5,6\}$ such that $a'\in\Int^{\ip_0}(b_i)$.
    Hence, $a'\in\Supp(b_1\half b_i)
\cap\Int^{\ip_0}(b_i)$,
    contradicting the edge constraint on $\{b_1,b_i\}$.
\end{proof}

\subsubsection{Impossibility for \texorpdfstring{$\Delta=5$}{}}\label{sec:delta5}

Recall that from \cref{lem:genatmost3small} when $\Delta=5$, $\ip_0$ can contain either two or three small colors. That means, the number of large colors in $\ip_0$ is either three or two. We first rule out the case when $\ip_0$ contains two small colors.

\begin{lemma}\label{lem:genDelta5exactly2}
    When $\Delta=5$, there is no $0.5$-round algorithm
    $\mathcal{A}_{\mathrm{normal}}$ that solves $\Pi_{1.5}$
    and for which $\ip_0$ contains exactly two small colors.
\end{lemma}

\begin{proof}
    Suppose, for contradiction, that such an algorithm
    exists. Without loss of generality, let $b_1,b_2$
    be the small colors and $b_3,b_4,b_5$ be the large
    colors in $\ip_0$.
Since $|\Int^{\ip_0}(b_i)|\geq 2$ for every
    $i\in\{3,4,5\}$, and the intersections are pairwise
    disjoint by \cref{lem:genintBandintB'disjoint}, we have $\bigcup_{i=3}^{5}\Int^{\ip_0}(b_i)=\op,$    as $|\op|=6$.

    By \cref{lem:gennotThickonBoth}, at least one of the opposite half-edges between $b_1\half b_2$ and $b_2\half b_1$ is thin. Without loss of generality, assume that $b_1\half b_2$
    is thin. By \cref{lem:gensmallIntersectionAlmostThick}, there exists a color $a\in\op$ and an $a$-blocker $y_a$ for $b_1$ such that, in every witness tuple  $(C_1,\dots,C_5)$ associated with the neighborhood $(b_1\mid b_2,b_3,b_4,b_5,y_a)$ the unique thin collection among $C_1,\dots,C_4$ is $C_1$.

    Applying \cref{lem:gen233} to the thin collection $C_1$ yields an $a'\in\op\setminus\{a\}$ such that $\insect C_2=\insect C_3=\insect C_4=\{a'\}.$
Since the intersections of the three large colors $b_3$, $b_4$ and $b_5$ cover $\op$, there exists an $i\in\{3,4,5\}$ such that $a'\in\Int^{\ip_0}(b_i)$. Hence, $ a'\in\Supp(b_1\half b_i)\cap\Int^{\ip_0}(b_i)$ contradicting the edge constraint on $\{b_1,b_i\}$.
\end{proof}

Next, we show that $\ip_0$ also cannot contain three small colors. However, proving this requires an additional structural property of thin half-edges, that we obtain by considering neighborhoods with repeated input colors.
We show that the support of a thin $\ip_0$-half-edge has
a large common intersection with the supports of any two
other $\ip_0$-half-edges incident on the same color.

\begin{lemma}
\label{lem:genDelta5repeatedb}
    Let $b,b'\in\ip_0$ be distinct colors such that
    $b\half b'$ is thin.
    Then, for any two distinct colors
    $b'',b'''\in\ip_0\setminus\{b,b'\}$, we have $ |\Supp(b\half b')\cap \Supp(b\half b'')\cap \Supp(b\half b''')|\geq 2.$
\end{lemma}

\begin{proof}
    Suppose, for contradiction, that there exists
    a color $a\in\op$ such that $ \Supp(b\half b')\cap
        \Supp(b\half b'')\cap
        \Supp(b\half b''')\subseteq\{a\}.$
    Consider the neighborhood $(b\mid b',b',b'',b''',y_a)$, where $y_a$ is an $a$-blocker for $b$, and let $(C_1,\dots,C_5)$ be an associated witness tuple.

    Since $b\half b'$ is thin and both $C_1,C_2\in \outh[b][b']$, therefore both $C_1$ and $C_2$ are thin. Applying \cref{lem:gen233} to $C_1$, we obtain $\insect C_2=\insect C_3=\insect C_4=\{a'\}$ for some $a'\in\op\setminus\{a\}$.
    Hence, $ a'\in\Supp(b\half b')\cap \Supp(b\half b'')\cap \Supp(b\half b'''),$ contradicting our assumption.
\end{proof}

Using \cref{lem:genDelta5repeatedb}, we now show that there cannot be any half-round algorithm solving $\Pi_{1.5}$ with three small colors in $\ip_0$.

\begin{lemma}\label{lem:genDelta5exactly3}
    When $\Delta=5$, there is no $0.5$-round algorithm
    $\mathcal{A}_{\mathrm{normal}}$ that solves $\Pi_{1.5}$
    and for which $\ip_0$ contains exactly three small colors.
\end{lemma}

\begin{proof}
    Suppose, for contradiction, that such an algorithm
    exists. Without loss of generality, let $b_1,b_2,b_3$
    be the small colors and $b_4,b_5$ be the large colors
    in $\ip_0$.

    Since $|\Int^{\ip_0}(b_i)|\geq 2$ for every
    $i\in\{4,5\}$, and the intersections are pairwise
    disjoint by \cref{lem:genintBandintB'disjoint}, we have $|\Int^{\ip_0}(b_4)\cup\Int^{\ip_0}(b_5)|\geq 4.$
    As $|\op|=6$, by pairwise disjointness of the intersections, at least one of the three small colors has an empty intersection.
    Without loss of generality, assume that $\Int^{\ip_0}(b_1)=\emptyset$.
  By \cref{lem:genThinDirectionDelta67}, we may further assume that $b_1\half b_2$ is the unique thin $\ip_0$-half-edge incident on $b_1$. By \cref{lem:genDelta5repeatedb}, we have $|\Supp(b_1\half b_2)\cap
        \Supp(b_1\half b_4)\cap
        \Supp(b_1\half b_5)|\geq 2.$

    On the other hand, \cref{lem:gendisjointSupport} yields $ \Supp(b_1\half b_2)\cap
        \Supp(b_1\half b_4)\cap
        \Supp(b_1\half b_5)
        \subseteq
        \op\setminus
        \bigl(\Int^{\ip_0}(b_4)\cup\Int^{\ip_0}(b_5)\bigr).$

However, $\big|\op\setminus
        \bigl(\Int^{\ip_0}(b_4)\cup\Int^{\ip_0}(b_5)\bigr)\big|\le 2$. Therefore, the inclusion must be an equality. That is, $  \Supp(b_1\half b_2)\cap
        \Supp(b_1\half b_4)\cap
        \Supp(b_1\half b_5)
        =
        \op\setminus
        \bigl(\Int^{\ip_0}(b_4)\cup\Int^{\ip_0}(b_5)\bigr).$

    Further, since $b_1\half b_2$ is the unique thin half-edge incident on $b_1$, by \cref{lem:gensmallIntersectionAlmostThick}, there exists a color $a\in\op$ and an $a$-blocker $y_a$ for $b_1$ such that, in every witness tuple $(C_1,\dots,C_5)$ associated with the neighborhood $(b_1\mid b_2,b_3,b_4,b_5,y_a),$ the collection $C_1\in \outh[b_1][b_2]$ is the only thin collection among $C_1,\dots,C_4$.
Now, \cref{lem:gen233} yields a color
    $a'\in\op\setminus\{a\}$ such that $\insect C_2=\insect C_3=\insect C_4=\{a'\}.$
 
    Since the supports on opposite half-edges are disjoint by \cref{lem:gendisjointSupport} and $C_3\in \outh[b_1][b_4]$ and $C_4\in \outh[b_1][b_5]$, we have that $ a'\notin
        \Int^{\ip_0}(b_4)\cup\Int^{\ip_0}(b_5)$. That is, $a'\in \op\setminus\bigl(\Int^{\ip_0}(b_4)\cup\Int^{\ip_0}(b_5)\bigr).$
  
    Therefore, $a'\in\Supp(b_1\half b_2)\cap
        \Supp(b_1\half b_4)\cap
        \Supp(b_1\half b_5).$
Again, since $C_2\in \outh[b_1][b_3]$, we also have $a'\in\Supp(b_1\half b_3)$. Hence, it follows
    that $ a'\in \bigcap_{i=2}^{5}\Supp(b_1\half b_i)
        =\Int^{\ip_0}(b_1),$ contradicting our assumption that $\Int^{\ip_0}(b_1)=\emptyset$.
\end{proof}

Combining the \cref{lem:genDelta5exactly2,lem:genDelta5exactly3} we finally show that $\Pi_{1.5}$ cannot be solved in half-rounds when $\Delta=5$.

\begin{theorem}\label{thm:Delta5}
    For $\Delta=5$, there is no $0.5$-round algorithm
    $\mathcal{A}_{\mathrm{normal}}$ that solves $\Pi_{1.5}$
    for all proper $11$-input colorings. Hence, no such algorithm exists.
\end{theorem}

\begin{proof}
    Suppose, for contradiction, that such an algorithm exists.
    By \cref{lem:genatmost3small}, $\ip_0$ contains
    either two or three small colors.
    However, both cases are ruled out by
    \cref{lem:genDelta5exactly2,lem:genDelta5exactly3}.
\end{proof}

\subsubsection{Impossibility for \texorpdfstring{$\Delta=4$}{}}

In this section we will show the impossibility result for $\Delta=4$ in a very similar way we did in \cref{sec:delta5}. When $\Delta=4$, by \cref{lem:genatmost3small}, $\ip_0$ also contains either two or three small colors when $\Delta=4$. 
We first rule out the case of two small colors.

\begin{lemma}\label{lem:B12large}
    When $\Delta=4$, there is no $0.5$-round algorithm
    $\mathcal{A}_{\mathrm{normal}}$ that solves $\Pi_{1.5}$
    and for which $\ip_0$ contains exactly two small colors.
\end{lemma}

\begin{proof}
    Suppose, for contradiction, that such an algorithm
    exists. Without loss of generality, let $b_1,b_2$
    be the small colors and $b_3,b_4$ be the large colors
    in $\ip_0$.
    Since $|\Int^{\ip_0}(b_i)|\geq 2$ for every
    $i\in\{3,4\}$, and the intersections of $b_3$ and $b_4$ are disjoint
    by \cref{lem:genintBandintB'disjoint}, we have $ |\Int^{\ip_0}(b_3)\cup\Int^{\ip_0}(b_4)|\geq 4.$
 
    Since $|\op|=5$, thus there exists a color $a\in\op$
    such that $\op\setminus\{a\}\subseteq
        \Int^{\ip_0}(b_3)\cup\Int^{\ip_0}(b_4).$
    Now, by \cref{lem:gennotThickonBoth}, at least one of the opposite half-edges between
    $b_1\half b_2$ and $b_2\half b_1$ is thin.
    Without loss of generality, let us assume that $b_1\half b_2$ is thin.
  Consider the neighborhood $(b_1\mid b_2,b_3,b_4,y_a)$, where $y_a$ is an $a$-blocker for $b_1$, and let $(C_1,\dots,C_4)$  be an associated witness tuple. Since $b_1\half b_2$ is thin and $C_1\in\outh[b_1][b_2]$, the collection $C_1$ is thin.

    Applying \cref{lem:gen233} to $C_1$ yields a color $a'\in\op\setminus\{a\}$ such that $\insect C_2=\insect C_3=\{a'\}$. This implies that $a'\in \Supp(b_1\half b_3)$ and $a'\in \Supp(b_1\half b_4)$. Recall that since $a'\in \op\setminus \{a\}$, therefore, $a'\in  \Int^{\ip_0}(b_3)\cup\Int^{\ip_0}(b_4) $.
    Thus, there exists an $i\in\{3,4\}$ such that $a'\in\Int^{\ip_0}(b_i)$.
    Hence, $a'\in\Supp(b_1\half b_i)\cap\Int^{\ip_0}(b_i),$ contradicting the edge constraint on $\{b_1,b_i\}$.
\end{proof}

To rule out the case of three small colors, we again show an additional structural property similar to \cref{lem:genDelta5repeatedb} in \cref{sec:delta5}.

\begin{lemma}
\label{lem:genRepeatedBDelta4}
    Let $b,b'\in\ip_0$ be distinct colors such that
    $b\half b'$ is thin.
    Then, for every $b''\in\ip_0\setminus\{b,b'\}$, we have $|\Supp(b\half b')\cap\Supp(b\half b'')| \geq 2.$
\end{lemma}

\begin{proof}
    Suppose, for contradiction, that there exists
    a color $a\in\op$ such that $ \Supp(b\half b')\cap\Supp(b\half b'')
        \subseteq\{a\}.$
    For any distinct $b',b''\in \ip_0$, consider the neighborhood $(b\mid b',b',b'',y_a)$,
    where $y_a$ is an $a$-blocker for $b$, and let
    $(C_1,\dots,C_4)$ be an associated witness tuple.

    Since $b\half b'$ is thin and both $C_1,C_2\in\outh[b][b']$, both $C_1$ and $C_2$
    are thin. Applying \cref{lem:gen233} to $C_1$,
    we obtain $\insect C_2=\insect C_3=\{a'\}$ for some
    $a'\in\op\setminus\{a\}$.
    Hence, $ a'\in\Supp(b\half b')\cap\Supp(b\half b''),$ contradicting our assumption.
\end{proof}

We now combine \cref{lem:genRepeatedBDelta4} with
the cyclicity of thin half-edges from \cref{lem:genThinDirectionDelta67} to rule out the
remaining case of three small colors.

\begin{lemma}\label{lem:B11large}
    When $\Delta=4$, there is no $0.5$-round algorithm
    $\mathcal{A}_{\mathrm{normal}}$ that solves $\Pi_{1.5}$
    and for which $\ip_0$ contains exactly three small colors.
\end{lemma}

\begin{proof}
    Suppose, for contradiction, that such an algorithm
    exists. Let $S$ be the set of three
    small colors in $\ip_0$. 

    For every $b\in S$, let $X_b=\bigcap_{b'\in S\setminus\{b\}}
        \Supp(b\half b').$
  By \cref{lem:genThinDirectionDelta67}, the unique
    thin $\ip_0$-half-edge incident on each $b\in S$
    is towards another color in $S$. Thus, for every $b\in S$, there exists a $b'\in S\setminus \{b\}$ for which the half-edge $b\half b'$ is thin. 
    Hence, by \cref{lem:genRepeatedBDelta4}, we have
    $|X_b|\geq 2$ for every $b\in S$.

    Furthermore, for any two distinct colors $b,b'\in S$,
    we have $X_b\subseteq\Supp(b\half b')$ and $X_{b'}\subseteq\Supp(b'\half b)$.
    Since the supports on opposite half-edges are disjoint by \cref{lem:gendisjointSupport}, it follows that $X_b\cap X_{b'}=\emptyset$.
   Therefore, the sets $(X_b)$ for every $ b\in S$ are pairwise
    disjoint subsets of $\op$. This yields $ |\op|\geq\sum_{b\in S}|X_b|\geq 6,$ contradicting $|\op|=5$.
\end{proof}

\cref{lem:B12large} and \cref{lem:B11large} together rules out the existence of any algorithm $\mathcal A_{\mathrm{normal}}$ that solves $\Pi_{1.5}$ in half-rounds.

\begin{theorem}\label{thm:Delta4}
    For $\Delta=4$, there is no $0.5$-round algorithm
    $\mathcal{A}_{\mathrm{normal}}$ that solves $\Pi_{1.5}$
    for all proper $9$-input colorings.
\end{theorem}

\begin{proof}
    Suppose, for contradiction, that such an algorithm
    exists. By \cref{lem:genatmost3small}, $\ip_0$ must contain either two or three small colors.
    However, both cases are ruled out by \cref{lem:B12large,lem:B11large}.
\end{proof}

\subsubsection{The final proof }
\thmMain*
\begin{proof}
    By \cref{lem:gennormalform} we obtain that for every $(2\Delta+1)$-coloring, if there exists an algorithm $\mathcal A$ that solves $\Pi_{1.5}$ in half-rounds, then there exists a normalised $0.5$-round algorithm $\mathcal A_{\mathrm{normal}}$ that solves $\Pi_{1.5}$. However, in \cref{thm:Delta4,thm:Delta5,thm:Delta6,thm:Delta7,thm:genDelta8} we show that such an algorithm $\mathcal A_{\mathrm{normal}}$ cannot exist for $\Delta\ge 4$. However, by \cref{lem:PiHalf} it follows that $0.5$-solvability of $\Pi_{1.5}$ is equivalent to $2$-round solvability of $\Pi_0$. Therefore, the problem $\Pi_0$ cannot be solved in $2$-rounds. That is there is no $2$-round algorithm that for all graphs with maximum degree $\Delta\ge 4$ and all input $(2\Delta+1)$-coloring computes a proper $(\Delta+1)$-coloring.
\end{proof}

\section{\texorpdfstring{Tight bounds for two-round color reduction for $\Delta=3$}{Two-round color reduction for degree three}}
\label{sec:delta3}

For $\Delta=3$, the threshold for two-round color reduction is different from that for $\Delta\geq 4$. In this section, we show that there exists a two-round $10\to 4$-reduction algorithm when $\Delta=3$. In order to show this, we give a $0.5$-round algorithm for $\Pi_{1.5}$ with $\ip=[10]$ and $\op=[4]$. To show that this is optimal, we prove that there is no half-round algorithm that solves $\Pi_{1.5}$ when $\ip=[11]$ and $\op=[4]$.

\subsection{\texorpdfstring{Upper bound: A two-round $10\to 4$ color-reduction}{A solution for 10-to-4 color reduction}}
The goal of this subsection is to show that when $\Delta=3$ we can reduce $10$ colors to $4$ colors using only two rounds of communication. However, we do not present a coloring algorithm. Instead, we show that there exists a label assignment to every half-edge that satisfies the node and the edge constraint on $\Pi_{1.5}$. Recall that, a label assignment to each half-edge is equivalent to a half-round solution of $\Pi_{1.5}$ since the solution of a half-round algorithm depends only on the endpoints of an edge and assigns exactly one label to every half-edge.

\begin{theorem}\label{thm:delta3upper}
    For $\Delta=3$, there exists a $0.5$-round algorithm
    solving $\Pi_{1.5}$ for every proper $10$-input coloring.
\end{theorem}
\begin{proof}
    Let $\ip=[10]$ and $\op=[4]$. We specify the family
    $\outh[x][y]$ for every pair of distinct input colors
    $x,y\in\ip$ as follows.
    \begin{itemize}
        \item   $ \outh[a][x]=\{\{\{a\}\}\}$, for every $a\in\op$ and $x\in\ip\setminus\{a\}$.
        \item  $ \outh[x][a]=\{\{\op\setminus\{a\}\}\}$, for every $x\in\{5,6,7,8,9\}$ and $a\in\op$.
        \item  $ \outh[10][x]=\left\{\binom{\op}{3}\right\}$, for every $x\in\ip\setminus\{10\}$.
        \item  $ \outh[x][10]=\{\{\{a\}\}:a\in\op\}$, for every $x\in\{5,6,7,8,9\}$.
    \end{itemize}
    It remains to specify the families associated with
    half-edges between distinct colors in $\{5,6,7,8,9\}$.
    We give the families of opposite half-edges side by side.

    \begingroup
    \small
    \renewcommand{\arraystretch}{1.4}
    \[
    \begin{array}{r@{\,=\,}l @{\qquad} r@{\,=\,}l}

    \outh[5][6] &
    \{\{\{1\}\},\{\{2,3\},\{3,4\}\}\} &
    \outh[6][5] &
    \{\{\{2\}\},\{\{1,4\},\{3,4\}\}\} \\

    \outh[5][7] &
    \{\{\{1\}\},\{\{3,4\},\{2,4\}\}\} &
    \outh[7][5] &
    \{\{\{3\}\},\{\{2,4\},\{1,2\}\}\} \\

    \outh[5][8] &
    \{\{\{1\}\},\{\{2,3\},\{2,4\}\}\} &
    \outh[8][5] &
    \{\{\{4\}\},\{\{1,3\},\{2,3\}\}\} \\

    \outh[6][7] &
    \{\{\{2\}\},\{\{1,3\},\{1,4\}\}\} &
    \outh[7][6] &
    \{\{\{3\}\},\{\{1,4\},\{2,4\}\}\} \\

    \outh[6][8] &
    \{\{\{2\}\},\{\{1,3\},\{3,4\}\}\} &
    \outh[8][6] &
    \{\{\{4\}\},\{\{1,3\},\{1,2\}\}\} \\

    \outh[7][8] &
    \{\{\{3\}\},\{\{1,4\},\{1,2\}\}\} &
    \outh[8][7] &
    \{\{\{4\}\},\{\{2,3\},\{1,2\}\}\} \\[6pt]

    \outh[5][9] &
    \left\{
    \begin{gathered}
        \{\{1\}\},\{\{3\}\},\\
        \{\{2\},\{3,4\}\},\{\{4\},\{2,3\}\}
    \end{gathered}
    \right\} &
    \outh[9][5] &
    \left\{\binom{\op}{3},\{\{2\}\},\{\{4\}\}\right\} \\

    \outh[6][9] &
    \left\{
    \begin{gathered}
        \{\{2\}\},\{\{3\}\},\\
        \{\{1\},\{3,4\}\},\{\{4\},\{1,3\}\}
    \end{gathered}
    \right\} &
    \outh[9][6] &
    \left\{\binom{\op}{3},\{\{1\}\},\{\{4\}\}\right\} \\

    \outh[7][9] &
    \left\{
    \begin{gathered}
        \{\{3\}\},\{\{1\}\},\\
        \{\{4\},\{1,2\}\},\{\{2\},\{1,4\}\}
    \end{gathered}
    \right\} &
    \outh[9][7] &
    \left\{\binom{\op}{3},\{\{2\}\},\{\{4\}\}\right\} \\

    \outh[8][9] &
    \left\{
    \begin{gathered}
        \{\{4\}\},\{\{3\}\},\\
        \{\{2\},\{1,3\}\},\{\{1\},\{2,3\}\}
    \end{gathered}
    \right\} &
    \outh[9][8] &
    \left\{\binom{\op}{3},\{\{1\}\},\{\{2\}\}\right\}

    \end{array}
    \]
    \endgroup

    This completes the specification of the algorithm.
    We now show that it satisfies the edge and node
    constraints of $\Pi_{1.5}$.

    The edge constraint is immediate for edges incident
    to a color in $\op$, since every collection on the
    opposite half-edge contains a set avoiding that color.
    Similarly, for edges incident to color $10$, every
    collection on the opposite half-edge contains a
    singleton, and hence contains a set disjoint from
    some set in $\binom{\op}{3}$.

    Now, consider an edge $\{x,9\}$ for $x\in\{5,6,7,8\}$. Every collection in $\outh[x][9]$ contains a singleton and therefore satisfies the edge constraint with $\binom{\op}{3}$. Moreover, for each singleton collection $\{\{a\}\}\in\outh[9][x]$, every collection in $\outh[x][9]$ contains a set avoiding $a$.
 
 Similarly, for any edge $\{x,y\}$ with $x,y\in\{5,6,7,8\}$, one can verify from the above assignment that for every pair of collections $C\in\outh[x][y]$ and $C'\in\outh[y][x]$, there exist sets $u\in C$ and $u'\in C'$ such that $u\cap u'=\emptyset$.

    Now we show that this assignment satisfies all possible node constraints too. 
For nodes with input color in $\op$ or with color $10$,
the node constraint is immediate from the construction.

For a node with input color $9$, if no neighbor has color
$10$, we choose collections consisting of $3$-element sets.
Otherwise, there are at most two
neighbors $x$ and $y$ with colors different from $10$. Observe that for every $x,y\in \ip\setminus \{9,10\} $, there exists $C\in \outh[9][x]$ and $C'\in \outh[9][y]$ with some $\{a\}\subseteq \insect C\cap\insect C'$ for some $a\in \op$. Thus, we can satisfy the node constraint by choosing the collection $\{\{a\}\}\in \outh[9][10]$.

Finally, consider a node with input color $a+4$, where
$a\in\op$. If no neighbor has color $a$, we can choose
collections whose sets all contain $a$.
Otherwise, we choose $\{\op\setminus\{a\}\}$ on a half-edge
towards color $a$. From the construction, one can directly
verify that, for any two remaining neighbor colors $y,z$,
there exist collections $C\in\outh[a+4][y]$ and
$C'\in\outh[a+4][z]$ such that $u\cap v\cap(\op\setminus\{a\})\neq\emptyset$ for every $u\in C,\ v\in C'.$
Thus, the node constraint is satisfied.
\end{proof}

 This two-round $10\to4$ color-reduction directly gives a $7\to4$ color-reduction when $\Delta=3$. That is, unlike when $\Delta\ge4$, we have a two-round $2\Delta+1\to \Delta+1$ color-reduction when $\Delta=3$. Furthermore, when $\Delta=2$, a two-round $2\Delta+1\to \Delta+1$ color-reduction means reducing only two colors. Hence this can be achieved by two iterations of simple color reduction.

\thmmainle*
\begin{proof}
    When $\Delta=3$, \cref{thm:delta3upper} implies the existence of a two-round $2\Delta+1\to \Delta+1$ color reduction. A two-round $2\Delta+1\to \Delta+1$ color-reduction can be obtained by iterating the simple color reduction twice when $\Delta=2$. For $\Delta=1$, it is trivial. Thus, when $\Delta\le 3$, we can reduce $(2\Delta+1)$ to $\Delta+1$ colors in two-rounds.
\end{proof}

\subsection{\texorpdfstring{Theorem~\ref{thm:main3}: No $11\to 4$ color reduction in two rounds}{Impossibility of 11-to-4 color reduction}}

 Suppose, for contradiction, that there exists a $0.5$-round algorithm solving $\Pi_{1.5}$ for every input $11$-coloring. Recall that for a $11\to4$ color-reduction $\ip=[11]$, and $\op=[4]$. By \cref{lem:gennormalform}, this algorithm can be normalised. Thus, let us assume there exists a half-round algorithm $\mathcal{A}_{\mathrm{normal}}$ that solves $\Pi_{1.5}$. In particular, when we consider $\mathcal A_{\mathrm{normal}}$, every color in $\ip_{\emptyset}$ has an $a$-blocker in $\ip$ for every $a\in\op$.

Recall that $\ip_{\emptyset}=\{x\in\ip\mid\Int(x)=\emptyset\}$. Since the intersections of the colors are pairwise disjoint, by \cref{lem:genintBandintB'disjoint}, we have $|\ip_{\emptyset}|\geq |\ip|-|\op|=7$. As before, fix a subset $\ip_0\subseteq\ip_{\emptyset}$ such that $|\ip_0|=|\ip|-|\op|=7$. For $\Delta\geq4$, we derived a contradiction by using structural properties of the half-edges between colors in $\ip_0$. For $\Delta=3$, we instead consider the colors in $\ip_0$ whose intersections remain empty even when restricted to $\ip_0$.

\begin{definition}
    Let $\ip_1=\{b\in\ip_0\mid\Int^{\ip_0}(b)=\emptyset\}$. An edge between two distinct colors in $\ip_1$ is called an $\ip_1$-edge.
\end{definition}

\begin{observation}\label{eq:delta3I1size} $\ip_1$ contains at least three elements.  
\end{observation}
\begin{proof}
    By \cref{lem:genintBandintB'disjoint}, for every $b\in\ip_0$ the sets $\Int^{\ip_0}(b)$ are pairwise disjoint. Since $|\op|=4$, at most four of these sets are nonempty. Consequently, $ |\ip_1|\geq |\ip_0|-|\op|=3.$
\end{proof}
We prove the impossibility by showing that in $\ip_1$ three colors cannot coexist in a valid output assignment.
However, for $\Delta=3$ we redefine the thick and thin collections as follows.

\begin{definition}
    We call a collection $C$ thick if all its sets have size at least three, and thin otherwise. A half-edge is thin if every collection in its output family is thin, and thick otherwise.
\end{definition}

 \begin{observation}\label{obs:delta3OppositeThick}
      If $C\in\outh[b][b']$ is thick, then for every $C'\in\outh[b'][b]$ there exists a singleton $\{a\}\in C'$ such that $a\notin\insect C$.
 \end{observation}
\begin{proof}
    By the edge constraint, the opposite half-edges of an edge cannot both be thick since any two subsets of $\op$ of size at least three intersect. If $C\in\outh[b][b']$ is thick, then for every $C'\in\outh[b'][b]$ there exists a singleton $\{a\}\in C'$ that witnesses the edge constraint of $\{b,b'\}$. Thus, there exists a set $u\in C$ with $a\notin u$, that is, $a\notin\insect C$.
\end{proof}

\subsubsection{Structural properties of $\ip_0$-half-edges.}\label{sec:I0}

In this section, we show that $\ip_0$ half edges have structural properties similar to the ones for $\Delta\ge 4$. We first establish the counterpart of \cref{lem:gen233}.

\begin{lemma}[One thin collection aligns the remaining collections]\label{lem:delta3ThinImplyCommonInt}
    Let $(C_1,C_2,C_3)$ be a witness tuple associated to the neighborhood $(b\mid x_1,x_2,x_3)$, where $b,x_1,x_2,x_3\in\ip_0$ (not necessarily distinct). If $C_i$ is thin for some $i\in[3]$, then there exists an $a\in\op$ such that $\insect C_j=\{a\}$ for every $j\in[3]\setminus\{i\}.$
\end{lemma}
\begin{proof}
    Without loss of generality, let us assume that $C_1$ is thin, and let $U\in C_1$ be a set of size at most two. Since each of $b$, $x_2$ and $x_3$ are in $\ip_0$, by \cref{lem:gensizeofCinB1}, we have $|\insect C_2|,|\insect C_3|\leq 1$. Since $(C_1,C_2,C_3)$ satisfies the node constraint, for every choice of $u_2\in C_2$ and $u_3\in C_3$ we have $U\cap u_2\cap u_3\neq\emptyset$. Applying \cref{lem:toolfor233} with $r=2$ gives $\insect C_2=\insect C_3=\{a\}$ for some $a\in U$.
\end{proof}

Now consider a color $b\in \ip_0$ and three other distinct colors $x_1,x_2,x_3\in \ip_0\setminus \{b\}$ such that $\Supp(b\half x_1)\cap \Supp(b\half x_2)\cap \Supp(b\half x_3)=\emptyset$. This color $b$ mimics a small color in $\ip_0$ when we consider $\Delta\ge 4$. Next, we show a counterpart of \cref{lem:gensmallIntersectionAlmostThick}.

\begin{lemma}[At most one thin collection]\label{cor:delta3AtmostOneThinGen}
    Let $b,x_1,x_2,x_3\in\ip_0$ and $\bigcap_{i\in[3]}\Supp(b\half x_i)=\emptyset$. Consider a neighborhood $(b\mid x_1,x_2,x_3)$ and let $(C_1,C_2,C_3)$ be any associated witness tuple. Then at most one of $C_1$, $C_2$ and $C_3$ can be thin.
\end{lemma}
\begin{proof}
    For contradiction, suppose that two collections $C_1$ and $C_2$ in the witness tuple are thin. Applying \cref{lem:delta3ThinImplyCommonInt} to each of $C_1$ and $C_2$ yields $\insect C_1=\insect C_2=\insect C_3=\{a\}$ for some $a\in\op$. Consequently, $a\in\bigcap_{i\in[3]}\Supp(b\half x_i)$, a contradiction.
\end{proof}

As observed before, the presence of a thick collection on a half-edge forces every collection on the opposite half-edge to contain a singleton. However, the singleton is not the only consequence. If a half-edge $x\half y$ is thick, then size of supports of the half-edges incident on $y$ occupies at least half of the output space $\op$.

\begin{lemma}\label{lem:delta3superThinimplySup2}
    Let $x,y,z\in\ip_0$ with $x\neq y$ and $z\neq y$. If $C\in\outh[x][y]$ is thick, then $$|\Supp(y\half z)\setminus\insect C|\geq2.$$
\end{lemma}
\begin{proof}
    Consider a witness tuple $(C_1,C_2,C_3)$ associated to the neighborhood $(y\mid x,z,z)$. Since $C\in \outh[x][y]$ is thick, then $C_1$ contains a singleton $\{a\}$ that witnesses the edge constraint on $\{x,y\}$. This implies that $a\notin\insect C$, i.e., $a\in \op\setminus \insect C$. By the node constraint at $y$, for every set $u_2\in C_2$ we have $\{a\}\cap u_2\neq \emptyset$. Hence, $a\in \insect C_2$ and this gives $a\in\Supp(y\half z)\setminus\insect C$.

    Now we show that $\Supp(y\half z)\setminus\insect C$ contains at least one color other than $a$. Let $y_a\in\ip$ be an $a$-blocker for $y$, which exists by \cref{lem:gennormalform}.
    Consider a witness tuple $(C'_1,C'_2,C'_3)$ associated to the neighborhood $(y\mid x,z,y_a)$.
    Again, $C'_1$ contains a singleton $\{a'\}$ that witnesses the edge constraint on $\{x,y\}$. Therefore, $a'\notin\insect C$, i.e., $a'\in \op\setminus \insect C$.
    The node constraint at $y$ implies that for every choice of sets $u_2'\in C_2'$ and $u_3'\in C_3'$ we have $a'\in u_2'$ and $a'\in u_3'$, respectively. That is, $a'\in\insect C_2'$ and $a'\in \insect C_3'$. This further implies that $a'\in\Supp(y\half z)\cap\Supp(y\half y_a)$. Since $y_a$ is an $a$-blocker for $y$, by the disjointness of opposite supports from \cref{lem:gendisjointSupport}, we have $a\notin\Supp(y\half y_a)$, and therefore $a'\neq a$. Thus $a$ and $a'$ are two distinct elements of $\Supp(y\half z)\setminus\insect C$, i.e., $|\Supp(y\half z)\setminus\insect C|\ge 2$.
\end{proof}

\subsubsection{Structural properties of $\ip_1$-half-edges.}\label{sec:I1}

For $\Delta=3$ we restrict the intersections even more and consider the structural properties for the colors in $\ip_1$. By using the fact that the restricted intersection of every color in $\ip_1$ is empty to show that a thin half-edge incident to such a color forces the supports on all its incident $\ip_0$-half-edges to occupy at least half of the output space $\op$.

\begin{lemma}\label{lem:delta3SuppSizeofb}
    Let $b\in\ip_1$ and $b'\in\ip_0\setminus\{b\}$. If $b\half b'$ is thin, then $|\Supp(b\half b')|\geq3$. Moreover, for every $y\in\ip_0\setminus\{b\}$, we have $|\Supp(b\half b')\cap\Supp(b\half y)|\geq2.$
\end{lemma}
\begin{proof}
    For every $y\in\ip_0\setminus\{b\}$, let $S_y=\Supp(b\half b')\cap\Supp(b\half y)$. We first show that for any two distinct colors $y,z\in\ip_0\setminus\{b\}$, $S_y\cap S_z\neq\emptyset.$
    
    For contradiction, suppose $S_y\cap S_z=\emptyset$. Consider a witness tuple $(C_1,C_2,C_3)$ associated to the neighborhood $(b\mid b',y,z)$. Since $b\half b'$ is thin, $C_1$ is thin. As $S_y\cap S_z=\emptyset$, by \cref{cor:delta3AtmostOneThinGen} at most one of $C_1$, $C_2$ and $C_3$ can be thin. Thus, both $C_2$ and $C_3$ are thick.
    Furthermore, since $C_1$ is thin, \cref{lem:delta3ThinImplyCommonInt} yields an $a\in\op$ such that $\insect C_2=\insect C_3=\{a\}$.

    Now applying \cref{lem:delta3superThinimplySup2} to the thick collections $C_2\in\outh[b][y]$ and $C_3\in\outh[b][z]$, respectively, we obtain that $ |\Supp(y\half z)\setminus\{a\}|\geq 2$ and $|\Supp(z\half y)\setminus\{a\}|\geq2.$
    Since $|\op\setminus\{a\}|=3$, this contradicts the disjointness of opposite supports.
    
    On the other hand, since $b\in\ip_1$, we have $\bigcap_{y\in\ip_0\setminus\{b\}} S_y
    =\Int^{\ip_0}(b)=\emptyset.$
Recall that the sets $S_y$, for $y\in\ip_0\setminus\{b\}$,
are pairwise intersecting and hence nonempty.
If $S_y=\{a\}$ for some $y\in\ip_0\setminus\{b\}$,
then pairwise intersection implies that $a\in S_z$
for every $z\in\ip_0\setminus\{b\}$. This contradicts
$\Int^{\ip_0}(b)=\emptyset$.
Therefore, $|S_y|\geq 2$ for every
$y\in\ip_0\setminus\{b\}$.

    Finally, since every $S_y$ is a subset of $\Supp(b\half b')$ of size at least two, if $|\Supp(b\half b')|\leq2$, then $S_y=\Supp(b\half b')$ for every $y\in \ip_0\setminus\{b\}$. This again contradicts that $ \bigcap_{y\in\ip_0\setminus\{b\}} S_y
        =\Int^{\ip_0}(b)=\emptyset.$ Hence $|\Supp(b\half b')|\geq3$.
\end{proof}

By \cref{lem:delta3SuppSizeofb}, a thin $\ip_1$-half-edge $x\half y$ has a support of size at least three. Since opposite supports are disjoint, the support of the opposite half-edge $y\half x$ has size at most one. We next show that this forces all other $\ip_0$-half-edges incident on $y$ to be thick.

\begin{lemma}\label{lem:delta3AllYsareBlockerForbandthick}
    Let $b\in\ip_1$ and $b'\in\ip_0\setminus\{b\}$. If $|\Supp(b\half b')|\leq1$, then $b\half y$ is thick for every $y\in\ip_0\setminus\{b,b'\}$.
\end{lemma}
\begin{proof}
    Let $a\in\op$ be such that $\Supp(b\half b')\subseteq\{a\}$. Since $\Int^{\ip_0}(b)=\emptyset$, there exists a color $z\in\ip_0\setminus\{b\}$ such that $a\notin\Supp(b\half z)$ and thus, $\Supp(b\half b')\cap\Supp(b\half z)=\emptyset.$
    For any $y\in\ip_0\setminus\{b,b'\}$, consider a witness tuple $(C_1,C_2,C_3)$ associated to the neighborhood $(b\mid b',z,y)$. If $C_3$ is thin, then by \cref{lem:delta3ThinImplyCommonInt} we have $\insect C_1=\insect C_2=\{a'\}$ for some $a'\in\op$. This implies $a'\in\Supp(b\half b')\cap\Supp(b\half z)$, a contradiction. Therefore, $C_3$ is thick, and hence $b\half y$ is thick.
\end{proof}

\subsubsection{Final proof for $\Delta=3$}

Finally, we combine the structural properties showed in \cref{sec:I0,sec:I1}
to prove that there is no $0.5$-round algorithm solving
$\Pi_{1.5}$ for any input $11$-coloring.

\thmmainthree*

\begin{proof}
    Suppose that such an algorithm exists. By \cref{lem:PiHalf} there exists a half-round algorithm $\mathcal A$ solving $\Pi_{1.5}$ for every input $11$-coloring. This further implies that this can be normalised to a half-round algorithm $\mathcal A_{\mathrm{normal}}$ by \cref{lem:gennormalform}. Thus, we consider the normalised algorithm $\mathcal A_{\mathrm{normal}}$.
    By our observation \eqref{eq:delta3I1size}, there exist three distinct colors $b_1,b_2,b_3\in\ip_1$. Since opposite half-edges cannot both be thick, without loss of generality assume that $b_1\half b_2$ is thin. By \cref{lem:delta3SuppSizeofb}, since $b_1\half b_2$ is thin and $b_i\in \ip_1$ we have that $|\Supp(b_1\half b_2)|\geq3$. However, the supports on opposite half-edges are disjoint by \cref{lem:gendisjointSupport}, and hence $ |\Supp(b_2\half b_1)|\leq1.$ Further, since $b_2\in \ip_1$, it follows from \cref{lem:delta3AllYsareBlockerForbandthick} that $b_2\half b_3$ is thick. Applying \cref{lem:delta3superThinimplySup2} to a thick collection in $C \in \outh[b_2][b_3]$, we obtain $|\Supp(b_3\half b_1)|\ge |\Supp(b_3\half b_1)\setminus \insect C|\geq2$.

    Moreover, since $b_1\half b_2$ is thin, \cref{lem:delta3SuppSizeofb} implies that $|\Supp(b_1\half b_3)|\geq2$. 
Now consider the edge $\{b_1,b_3\}$. At least one of the opposite half-edges between $b_1\half b_3$ and $b_3\half b_1$ must be thin. By \cref{lem:delta3SuppSizeofb}, if $b_1\half b_3$ is thin then $|\Supp(b_1\half b_3)|\ge3$ and if $b_3\half b_1$ is thin then $|\Supp(b_3\half b_1)|\ge3$. Since, $|\op|=4$ and both $|\Supp(b_1\half b_3)|\ge 2$ and $|\Supp(b_3\half b_1)|\ge 2$, this contradicts the disjointness of opposite supports by \cref{lem:gendisjointSupport}.
\end{proof}

\section{Two rounds are better than one round twice}
\label{sec:general-upper-bound}
In this section we show the following result.

\twoRoundDelta*

\begin{proof} Note that the task is to remove
exactly three colors from the coloring (by recoloring nodes with these colors).
Denoting the colors by $\{1,\ldots,2\Delta-2\}$, we can pick the colors
to be removed as $2\Delta-1$, $2\Delta$, and $2\Delta+1$, which we
denote by $b_1,b_2,b_3$, respectively, for shorter notation.
We also split the output colors $A=\{1,\ldots,2\Delta-2\}$
equally
into $A_1:=\{1,\ldots,\Delta-1\}$ and $A_2:=\{\Delta,\ldots,2\Delta-2\}$.

The strategy is simple: In the first round, we try to recolor nodes with
colors $b_1$ and $b_2$, and do not recolor any $b_3$-node at all.
We proceed as follows for a $b_1$-node $v$: if $v$ does not see a $b_2$-node in its
neighborhood, it simply chooses a free color in $A$ (that is, a color
that does not appear in its neighborhood). As we assume $\Delta\geq 3$, we have that
 $2\Delta-2\geq\Delta+1$, so such a color exists.
If $v$ does see a $b_2$-node, it chooses a free color in $A_1$ if available.
Otherwise, it keeps its color for the second round. The handling of $b_2$-nodes
is symmetric, picking a color from $A_2$ if neighboring a $b_1$-node.

The key insight is the following: the only case that a $b_1$-node is not
recolored in the first round is that it has in its neighborhood $b_2$ and all
the $\Delta-1$ colors in $A_1$, and symmetrically for $b_2$-nodes.
In particular, such nodes do not have $b_3$ as neighbors, so
all nodes that are neighbors of $b_3$ have a color from $A$
after the first round. Hence, in the second round, $b_3$-nodes can simply
pick a free color.

It remains to handle the remaining $b_1$- and $b_2$-nodes.
For a $b_1$-node $v$, there are two cases: if the $b_2$-neighbor $w$ has been
recolored in the first round, $v$ just picks a free color. If not,
$v$ has all $A_1$ colors in its neighborhood, and $w$ has all $A_2$ colors
in its neighborhood. So, if $v$ recolors to $\Delta$ (or any other color
in $A_2$) and $w$ recolors to $1$ (or any other color in $A_1$), no conflict
occurs in the protocol, proving the theorem.
\end{proof}

Observe that \Cref{thm:twoRoundDelta} cannot be extended to $\Delta=2$, as it would ask for computing a coloring with $2\Delta-2=2$ colors which cannot be done in $o(n)$ rounds.

\section{Conclusion}

In this paper, we studied two-round solutions for the $m'$-to-$m$ color-reduction problem.
Our main impossibility result proves that for every
$\Delta\geq4$, no two-round algorithm can reduce a proper
$(2\Delta+1)$-coloring to a proper $(\Delta+1)$-coloring.
For $\Delta=3$, we obtain a tight bound on the number of input
colors that can be reduced to four colors in two rounds:
while a $10$-to-$4$ color reduction is possible, an
$11$-to-$4$ color reduction is not.

More generally, we showed that a two-round color-reduction algorithm can actually outperform repeated applications of the best one-round algorithm of~\cite{Maus23} for any $\Delta\geq 3$. In particular, we obtained a $(2\Delta+1)$-to-$(2\Delta-2)$ color reduction in two rounds for every $\Delta\geq 3$, which is unachievable by simply iterating the best one-round procedure.

Several questions remain open. A natural direction is to
determine, for every $\Delta\geq4$, the largest number of
input colors $m'\leq 2\Delta$ for which an
$m'$-to-$(\Delta+1)$ color reduction is possible in two rounds. For one-round algorithms recoloring nodes in $[m]$ does not give any additional leverage~\cite{Maus23}. As we already proved that two-round algorithms are better than iterated one-round algorithms, another natural direction is to prove the lower bound on the number of input colors required for two-round $m'$-to-$m$ color reduction for general $\Delta$. We believe that the techniques developed in this work provide a promising foundation for extending these results to arbitrary maximum degree.

\paragraph*{AI disclosure}

The main ideas, technical contributions, and results of this paper were developed by the authors. We used ChatGPT (6.1sol, 6 Astra) to assist with structuring the manuscript, proofreading, improving the exposition, drafting the overview section, and preparing illustrative figures. All AI-assisted content was reviewed and verified by the authors, who take full responsibility for the content of this paper.

\bibliography{ref}

@String{DISC    = {the International Symposium on Distributed Computing (DISC)}}

@String{FOCS    = {the Proceedings of the Symposium on Foundations of Computer Science (FOCS)}}

@String{PODC    = {the Proceedings of the ACM Symposium on Principles of Distributed Computing (PODC)}}

@String{SODA    = {the Proceedings of the ACM-SIAM Symposium on Discrete Algorithms (SODA)}}

@String{STOC    = {the Proceedings of the Annual ACM Symposium on Theory of Computing (STOC)}}

@book{BE13,
author = {Barenboim, Leonid and Elkin, Michael},
title = {Distributed Graph Coloring: Fundamentals and Recent Developments},
year = {2013},
isbn = {1627050183},
publisher = {Morgan \& Claypool Publishers},
}

@article{FP24,
  author       = {Pierre Fraigniaud and
                  Ami Paz},
  title        = {The topology of local computing in networks},
  journal      = {J. Appl. Comput. Topol.},
  volume       = {8},
  number       = {4},
  pages        = {1069--1098},
  year         = {2024},
  url          = {https://doi.org/10.1007/s41468-024-00185-6},
  doi          = {10.1007/S41468-024-00185-6},
  bibsource    = {dblp computer science bibliography, https://dblp.org}
}

@Article{KMW16,
	author = 	 {F. Kuhn and T. Moscibroda and R. Wattenhofer},
	title = 	 {Local Computation: Lower and Upper Bounds},
	journal = 	 {J.~of the ACM},
	year = 	 2016,
	volume = 	 63,
	number = 	 2}

@inproceedings{BGKO22,
author = {Balliu, Alkida and Ghaffari, Mohsen and Kuhn, Fabian and Olivetti, Dennis},
title = {Node and Edge Averaged Complexities of Local Graph Problems},
year = {2022},
isbn = {9781450392624},
publisher = {Association for Computing Machinery},
address = {New York, NY, USA},
url = {https://doi.org/10.1145/3519270.3538419},
doi = {10.1145/3519270.3538419},
booktitle = {Proceedings of the 2022 ACM Symposium on Principles of Distributed Computing},
pages = {4–14},
numpages = {11},
location = {Salerno, Italy},
series = {PODC'22}
}

@InProceedings{Balliu2019-focs-best,
  author    = {Alkida Balliu and Sebastian Brandt and Juho Hirvonen and Dennis Olivetti and Mikaël Rabie and Jukka Suomela},
  booktitle = FOCS,
  title     = {{Lower Bounds for Maximal Matchings and Maximal Independent Sets}},
  year      = {2019},
}

@InProceedings{Balliu2020-ruling,
  author    = {Balliu, Alkida and Brandt, Sebastian and Olivetti, Dennis},
  booktitle = FOCS,
  title     = {{Distributed Lower Bounds for Ruling Sets}},
  year      = {2020},
  pages     = {365-376},
  doi       = {10.1109/FOCS46700.2020.00042},
}

@inproceedings{SV93,
  author       = {Mario Szegedy and
                  Sundar Vishwanathan},
  editor       = {S. Rao Kosaraju and
                  David S. Johnson and
                  Alok Aggarwal},
  title        = {Locality based graph coloring},
  booktitle    = {Proceedings of the Twenty-Fifth Annual {ACM} Symposium on Theory of
                  Computing, May 16-18, 1993, San Diego, CA, {USA}},
  pages        = {201--207},
  publisher    = {{ACM}},
  year         = {1993},
  url          = {https://doi.org/10.1145/167088.167156},
  doi          = {10.1145/167088.167156}
}

@inproceedings{KW06,
  author       = {Fabian Kuhn and
                  Roger Wattenhofer},
  editor       = {Eric Ruppert and
                  Dahlia Malkhi},
  title        = {On the complexity of distributed graph coloring},
  booktitle    = {Proceedings of the Twenty-Fifth Annual {ACM} Symposium on Principles
                  of Distributed Computing, {PODC} 2006, Denver, CO, USA, July 23-26,
                  2006},
  pages        = {7--15},
  publisher    = {{ACM}},
  year         = {2006},
  url          = {https://doi.org/10.1145/1146381.1146387},
  doi          = {10.1145/1146381.1146387},
  }

@InProceedings{Chang2016a,
	author    = {Yi{-}Jun Chang and Tsvi Kopelowitz and Seth Pettie},
	title     = {{An Exponential Separation between Randomized and Deterministic Complexity in the {LOCAL} Model}},
	booktitle = FOCS,
	year      = {2016},
	pages     = {615--624},
}

@inproceedings{JMS25,
  author       = {Manuel Jakob and
                  Yannic Maus and
                  Florian Schager},
  editor       = {Dariusz R. Kowalski},
  title        = {Towards Optimal Distributed Edge Coloring with Fewer Colors},
  booktitle    = {39th International Symposium on Distributed Computing, {DISC} 2025,
                  Berlin, Germany, October 27-31, 2025},
  series       = {LIPIcs},
  pages        = {37:1--37:26},
  publisher    = {Schloss Dagstuhl - Leibniz-Zentrum f{\"{u}}r Informatik},
  year         = {2025},
  url          = {https://doi.org/10.4230/LIPIcs.DISC.2025.37},
  doi          = {10.4230/LIPICS.DISC.2025.37},
  bibsource    = {dblp computer science bibliography, https://dblp.org}
}

@article{ExponentialSeparation,
  author       = {Yi{-}Jun Chang and
                  Tsvi Kopelowitz and
                  Seth Pettie},
  title        = {An Exponential Separation between Randomized and Deterministic Complexity
                  in the {LOCAL} Model},
  journal      = {{SIAM} J. Comput.},
  volume       = {48},
  number       = {1},
  pages        = {122--143},
  year         = {2019},
  url          = {https://doi.org/10.1137/17M1117537},
  doi          = {10.1137/17M1117537},
  bibsource    = {dblp computer science bibliography, https://dblp.org}
}

@inproceedings{SmallPalettes,
  author       = {Yi{-}Jun Chang and
                  Qizheng He and
                  Wenzheng Li and
                  Seth Pettie and
                  Jara Uitto},
  editor       = {Artur Czumaj},
  title        = {The Complexity of Distributed Edge Coloring with Small Palettes},
  booktitle    = {Proceedings of the Twenty-Ninth Annual {ACM-SIAM} Symposium on Discrete
                  Algorithms, {SODA} 2018, New Orleans, LA, USA, January 7-10, 2018},
  pages        = {2633--2652},
  publisher    = {{SIAM}},
  year         = {2018},
  url          = {https://doi.org/10.1137/1.9781611975031.168},
  doi          = {10.1137/1.9781611975031.168},
  bibsource    = {dblp computer science bibliography, https://dblp.org}
}

@inproceedings{BFHKLRSU_stoc16,
  author       = {Sebastian Brandt and
                  Orr Fischer and
                  Juho Hirvonen and
                  Barbara Keller and
                  Tuomo Lempi{\"{a}}inen and
                  Joel Rybicki and
                  Jukka Suomela and
                  Jara Uitto},
  HIDEeditor       = {Daniel Wichs and
                  Yishay Mansour},
  title        = {A lower bound for the distributed {Lov{\'{a}}sz} local lemma},
  booktitle    = STOC,
  pages        = {479--488},
  publisher    = {{ACM}},
  year         = {2016},
  url          = {https://doi.org/10.1145/2897518.2897570},
  doi          = {10.1145/2897518.2897570},
  bibsource    = {dblp computer science bibliography, https://dblp.org}
}

@inproceedings{Kuh09,
author = {Kuhn, Fabian},
title = {Weak graph colorings: distributed algorithms and applications},
booktitle = {Proceedings of the Twenty-First Annual ACM Symposium on Parallelism in Algorithms and Architectures},
year = {2009},
isbn = {9781605586069},
publisher = {Association for Computing Machinery},
address = {New York, NY, USA},
url = {https://doi.org/10.1145/1583991.1584032},
doi = {10.1145/1583991.1584032}
}

@InProceedings{RG20,
  author    = {V{\'{a}}clav Rozho\v{n} and Mohsen Ghaffari},
  booktitle = STOC,
  title     = {{Polylogarithmic-time Deterministic Network Decomposition and Distributed Derandomization}},
  year      = {2020},
  pages     = {350--363},
}

@InProceedings{Bar15,
	author =       {L. Barenboim},
	title =        {Deterministic ({$\Delta$} + 1)-Coloring in Sublinear (in {$\Delta$}) Time in Static, Dynamic and Faulty Networks},
	booktitle = {Proc.~34th ACM Symposium on Principles
	of Distributed Computing (PODC)},
	year =      2015,
	pages =     {345--354}}

@inproceedings{FHK16,
  TITLE = {{Local Conflict Coloring}},
  AUTHOR = {Fraigniaud, Pierre and Heinrich, Marc and Kosowski, Adrian},
  URL = {https://inria.hal.science/hal-01223494},
  BOOKTITLE = {{FOCS 2016 - 57th Annual IEEE Symposium on Foundations of Computer Science}},
  ADDRESS = {New Brunswick, NJ, United States},
  YEAR = {2016},
  MONTH = Oct,
  HAL_ID = {hal-01223494},
  HAL_VERSION = {v2},
}

@inproceedings{BEG18,
  author = {Barenboim, Leonid and Elkin, Michael and Goldenberg, Uri},
  title = {Locally-Iterative Distributed (${\Delta+1}$)-Coloring below Szegedy-Vishwanathan Barrier, and Applications to Self-Stabilization and to Restricted-Bandwidth Models},
  booktitle = {Proceedings of the 2018 ACM Symposium on Principles of Distributed Computing},
  year = {2018},
  isbn = {9781450357951},
  publisher = {Association for Computing Machinery},
  address = {New York, NY, USA},
  url = {https://doi.org/10.1145/3212734.3212769},
  doi = {10.1145/3212734.3212769},
  pages = {437--446},
  location = {Egham, United Kingdom},
  series = {PODC '18}
}

@inproceedings{MT20,
  title={Local Conflict Coloring Revisited: Linial for Lists},
  author={Yannic Maus and Tigran Tonoyan},
  booktitle={International Symposium on Distributed Computing},
  year={2020},
  url={https://api.semanticscholar.org/CorpusID:220871171}
}

@article{BE09,
author = {Barenboim, Leonid and Elkin, Michael},
year = {2009},
month = {01},
pages = {},
title = {Distributed ${(\Delta + 1)}$-coloring in linear (in ${\Delta}$) time},
volume = {43},
journal = {SIAM Journal on Computing},
doi = {10.1145/1536414.1536432}
}

@article{BEK14,
author = {Barenboim, Leonid and Elkin, Michael and Kuhn, Fabian},
title = {Distributed ${(\Delta+1)}$-Coloring in Linear (in ${\Delta}$) Time},
journal = {SIAM Journal on Computing},
volume = {43},
number = {1},
pages = {72-95},
year = {2014},
doi = {10.1137/12088848X
},
}

@inproceedings{HKMS16,
  title={Polynomial Lower Bound for Distributed Graph Coloring in a Weak LOCAL Model},
  author={Dan Hefetz and Fabian Kuhn and Yannic Maus and Angelika Steger},
  booktitle={International Symposium on Distributed Computing},
  year={2016},
  url={https://api.semanticscholar.org/CorpusID:9606137}
}

@article{Maus23,
title = "Distributed Graph Coloring Made Easy",
author = "Yannic Maus",
note = "DBLP License: DBLP's bibliographic metadata records provided through http://dblp.org/ are distributed under a Creative Commons CC0 1.0 Universal Public Domain Dedication. Although the bibliographic metadata records are provided consistent with CC0 1.0 Dedication, the content described by the metadata records is not. Content may be subject to copyright, rights of privacy, rights of publicity and other restrictions.",
year = "2023",
month = dec,
day = "14",
doi = "10.1145/3605896",
language = "English",
volume = "10",
pages = "21:1--21:21",
journal = "ACM Transactions on Parallel Computing",
issn = "2329-4957",
publisher = "Association for Computing Machinery (ACM)",
number = "4",
}

@Article{linial92,
	author = 	 {Nati Linial},
	title = 	 {Locality in Distributed Graph Algorithms},
	journal = 	 {SIAM Journal on Computing},
	year = 	 1992,
	volume =	 21,
	number =	 1,
	pages =	 {193--201}
}

@inproceedings{Brandt19,
author = {Brandt, Sebastian},
title = {An Automatic Speedup Theorem for Distributed Problems},
booktitle = {Proceedings of the 2018 ACM Symposium on Principles of Distributed Computing},
year = {2019},
isbn = {9781450362177},
publisher = {Association for Computing Machinery},
address = {New York, NY, USA},
url = {https://doi.org/10.1145/3293611.3331611},
doi = {10.1145/3293611.3331611},
pages = {379–388},
numpages = {10},
location = {Toronto ON, Canada},
series = {PODC '19}
}

@inproceedings{BBKOS25,
  author       = {Alkida Balliu and
                  Sebastian Brandt and
                  Fabian Kuhn and
                  Dennis Olivetti and
                  Joonatan Saarhelo},
  editor       = {Dariusz R. Kowalski},
  title        = {Towards Fully Automatic Distributed Lower Bounds},
  booktitle    = {39th International Symposium on Distributed Computing, {DISC} 2025,
                  Berlin, Germany, October 27-31, 2025},
  series       = {LIPIcs},
  pages        = {13:1--13:19},
  publisher    = {Schloss Dagstuhl - Leibniz-Zentrum f{\"{u}}r Informatik},
  year         = {2025},
  url          = {https://doi.org/10.4230/LIPIcs.DISC.2025.13},
  doi          = {10.4230/LIPICS.DISC.2025.13},
  bibsource    = {dblp computer science bibliography, https://dblp.org}
}

@inproceedings{BBKO21,
author = {Balliu, Alkida and Brandt, Sebastian and Kuhn, Fabian and Olivetti, Dennis},
title = {Improved Distributed Lower Bounds for MIS and Bounded (Out-)Degree Dominating Sets in Trees},
year = {2021},
isbn = {9781450385480},
publisher = {Association for Computing Machinery},
address = {New York, NY, USA},
url = {https://doi.org/10.1145/3465084.3467901},
doi = {10.1145/3465084.3467901},
booktitle = {Proceedings of the 2021 ACM Symposium on Principles of Distributed Computing},
pages = {283–293},
numpages = {11},
location = {Virtual Event, Italy},
series = {PODC'21}
}

@article{BBO22,
author = {Balliu, Alkida and Brandt, Sebastian and Olivetti, Dennis},
title = {Distributed Lower Bounds for Ruling Sets},
journal = {SIAM Journal on Computing},
volume = {51},
number = {1},
pages = {70-115},
year = {2022},
doi = {10.1137/20M1381770},

URL = { 
    
        https://doi.org/10.1137/20M1381770
    
    

},
eprint = { 
    
        https://doi.org/10.1137/20M1381770
    
    

}
}

@inproceedings{BBKO22,
author = {Balliu, Alkida and Brandt, Sebastian and Kuhn, Fabian and Olivetti, Dennis},
title = {Distributed $\Delta$-coloring plays hide-and-seek},
year = {2022},
isbn = {9781450392648},
publisher = {Association for Computing Machinery},
address = {New York, NY, USA},
url = {https://doi.org/10.1145/3519935.3520027},
doi = {10.1145/3519935.3520027},
booktitle = {Proceedings of the 54th Annual ACM SIGACT Symposium on Theory of Computing},
pages = {464–477},
numpages = {14},
location = {Rome, Italy},
series = {STOC 2022}
}

@inproceedings{GG23,
author = {Ghaffari, Mohsen and Grunau, Christoph},
title = {Faster Deterministic Distributed MIS and Approximate Matching},
year = {2023},
isbn = {9781450399135},
publisher = {Association for Computing Machinery},
address = {New York, NY, USA},
url = {https://doi.org/10.1145/3564246.3585243},
doi = {10.1145/3564246.3585243},
booktitle = {Proceedings of the 55th Annual ACM Symposium on Theory of Computing},
pages = {1777–1790},
numpages = {14},
location = {Orlando, FL, USA},
series = {STOC 2023}
}

@article{BEG21,
author = {Barenboim, Leonid and Elkin, Michael and Goldenberg, Uri},
title = {Locally-iterative Distributed ($\Delta$ + 1)-coloring and Applications},
year = {2021},
issue_date = {February 2022},
publisher = {Association for Computing Machinery},
address = {New York, NY, USA},
volume = {69},
number = {1},
issn = {0004-5411},
url = {https://doi.org/10.1145/3486625},
doi = {10.1145/3486625},
journal = {J. ACM},
month = dec,
articleno = {5},
numpages = {26}
}

@article{Ber22,
title = {A fast distributed algorithm for {$(\Delta+1)$}-edge-coloring},
journal = {Journal of Combinatorial Theory, Series B},
volume = {152},
pages = {319-352},
year = {2022},
issn = {0095-8956},
doi = {https://doi.org/10.1016/j.jctb.2021.10.004},
url = {https://www.sciencedirect.com/science/article/pii/S009589562100085X},
author = {Anton Bernshteyn}
}

@article{BE11,
author = {Barenboim, Leonid and Elkin, Michael},
title = {Deterministic Distributed Vertex Coloring in Polylogarithmic Time},
year = {2011},
issue_date = {October 2011},
publisher = {Association for Computing Machinery},
address = {New York, NY, USA},
volume = {58},
number = {5},
issn = {0004-5411},
url = {https://doi.org/10.1145/2027216.2027221},
doi = {10.1145/2027216.2027221},
journal = {J. ACM},
month = oct,
articleno = {23},
numpages = {25}
}

@article{CLP20,
  title={Distributed {($\Delta+1$)}-Coloring via Ultrafast Graph Shattering},
  author={Chang, Yi-Jun and Li, Wenzheng and Pettie, Seth},
  journal={SIAM Journal of Computing},
  volume={49},
  number={3},
  pages={497--539},
  year={2020},
  publisher={SIAM}
}

@InProceedings{RS15,
author="Rybicki, Joel
and Suomela, Jukka",
editor="Scheideler, Christian",
title="Exact Bounds for Distributed Graph Colouring",
booktitle="Structural Information and Communication Complexity",
year="2015",
publisher="Springer International Publishing",
address="Cham",
pages="46--60",
isbn="978-3-319-25258-2"
}

@inproceedings{GK21,
  author       = {Mohsen Ghaffari and
                  Fabian Kuhn},
  title        = {Deterministic Distributed Vertex Coloring: Simpler, Faster, and without
                  Network Decomposition},
  booktitle    = {62nd {IEEE} Annual Symposium on Foundations of Computer Science, {FOCS}
                  2021, Denver, CO, USA, February 7-10, 2022},
  pages        = {1009--1020},
  publisher    = {{IEEE}},
  year         = {2021},
  url          = {https://doi.org/10.1109/FOCS52979.2021.00101},
  doi          = {10.1109/FOCS52979.2021.00101},
  bibsource    = {dblp computer science bibliography, https://dblp.org}
}

@inproceedings{BBN26,
  author       = {Yann Bourreau and
                  Sebastian Brandt and
                  Alexandre Nolin},
  editor       = {Kasper Green Larsen and
                  Barna Saha},
  title        = {Faster Distributed {\(\Delta\)}-Coloring via a Reduction to {MIS}},
  booktitle    = {Proceedings of the 2026 Annual {ACM-SIAM} Symposium on Discrete Algorithms,
                  {SODA} 2026, Vancouver, BC, Canada, January 11-14, 2026},
  pages        = {4481--4500},
  publisher    = {{SIAM}},
  year         = {2026},
  url          = {https://doi.org/10.1137/1.9781611978971.162},
  doi          = {10.1137/1.9781611978971.162},
  bibsource    = {dblp computer science bibliography, https://dblp.org}
}

@inproceedings{GG24,
  author       = {Mohsen Ghaffari and
                  Christoph Grunau},
  title        = {Near-Optimal Deterministic Network Decomposition and Ruling Set, and
                  Improved {MIS}},
  booktitle    = {65th {IEEE} Annual Symposium on Foundations of Computer Science, {FOCS}
                  2024, Chicago, IL, USA, October 27-30, 2024},
  pages        = {2148--2179},
  publisher    = {{IEEE}},
  year         = {2024},
  url          = {https://doi.org/10.1109/FOCS61266.2024.00007},
  doi          = {10.1109/FOCS61266.2024.00007},
  bibsource    = {dblp computer science bibliography, https://dblp.org}
}

@misc{fk26,
      title={Distributed $(\Delta+1)$-Coloring in $O(\sqrt{\Delta}+\log^* n)$ Rounds}, 
      author={Marc Fuchs and Fabian Kuhn},
      year={2026},
      eprint={2610.16575},
      archivePrefix={arXiv},
      primaryClass={cs.DS},
      url={https://arxiv.org/abs/2610.16575}, 
}
\appendix
\section{Missing Proofs of \cref{sec:lower-bound}}\label{apen:missingproofs}
Here we present the proof of \cref{lem:PiHalf} which states that,
\pihalf*
\begin{proof}
    By \Cref{def:opR,def:opRbar} we know that $\Pi_{1.5}=\mathcal{R}(\bar{\mathcal{R}}(\mathcal{R}(\Pi_0))$. We now unfold this step-by-step. First, by applying $\mathcal{R}$ on $\Pi_0$ (\Cref{def:2delta1todelta1coloring}) we obtain $\Pi_{0.5}=\mathcal{R}(\Pi_0)$ as follows.
    \begin{align*}
    \Sigma_{\Pi_{0.5}}&=2^\op\setminus\{\{\}\},\\
    \mathcal{E}_{\Pi_{0.5}}&= \{\{s_1,s_2\} \subseteq_m \Sigma_{\Pi_{0.5}} \mid (\forall~ x_1\in s_1)(\forall x_2\in s_2): \{x_1,x_2\}\in \mathcal{E}_{\Pi_0} \}\\
    &=\{\{s_1,s_2\}\subseteq_m\Sigma_{\Pi_{0.5}} \mid s_1\cap s_2=\emptyset\},\\ 
   \mathcal{N}_{\Pi_{0.5}}&=
\{\{s_1,\dots,s_\Delta\}\subseteq_m\Sigma_{\Pi_{0.5}}
\mid
(\exists x_1\in s_1,\dots,x_\Delta\in s_\Delta):
\{x_1,\dots,x_\Delta\}\in\mathcal{N}_{\Pi_0}\}\\
&=\{\{s_1,\dots,s_\Delta\}\subseteq_m\Sigma_{\Pi_{0.5}}
\mid \bigcap_{i=1}^{\Delta}s_i\neq\emptyset\}.
\end{align*} 
Next, by applying $\bar{\mathcal{R}}$ to $\mathcal{R}(\Pi_0)$ we obtain $\Pi_1=\bar{\mathcal{R}}(\mathcal{R}(\Pi_0))$ as follows.
  \begin{align*}
      \Sigma_{\Pi_{1}}&=2^{\Sigma_{\Pi_{0.5}}}\setminus\{\{\}\},\\
      \mathcal{E}_{\Pi_{1}}&= \{\{C_1,C_2\} \subseteq_m \Sigma_{\Pi_{1}}\mid (\exists s_1\in C_1)(\exists s_2\in C_2) : \{s_1,s_2\}\in \mathcal{E}_{\Pi_{0.5}} \}\\
                        &=\{\{C_1,C_2\}\subseteq_m \Sigma_{\Pi_{1}} \mid (\exists s_1\in C_1)(\exists s_2\in C_2) : s_1\cap s_2=\emptyset\},\\
        \mathcal{N}_{\Pi_{1}}&=\{\{C_1,\dots,C_\Delta\} \subseteq_m \Sigma_{\Pi_{1}}\mid (\forall s_1\in C_1,\dots,s_\Delta\in C_\Delta) : \{s_1,\dots,s_\Delta\}\in \mathcal{N}_{\Pi_{0.5}} \},\\
        &=\{\{C_1,\dots,C_\Delta\}\subseteq_m\Sigma_{\Pi_1}
    \mid (\forall s_1\in C_1,\dots,s_\Delta\in C_\Delta):\bigcap_{i=1}^{\Delta}s_i\neq\emptyset\}
  \end{align*}

Finally, by applying the operator $\mathcal{R}$ to $\Pi_{1}$ we obtain our problem $\Pi_{1.5}=\mathcal{R}(\bar{\mathcal{R}}(\mathcal{R}(\Pi_0))$. 
  \begin{align*}
    \Sigma_{\Pi_{1.5}}&=2^{\Sigma_{\Pi_{1}}}\setminus\{\{\}\},\\
    \mathcal{E}_{\Pi_{1.5}}&= \{\{Y_1,Y_2\}\subseteq_m \Sigma_{\Pi_{1.5}}\mid (\forall C_1\in Y_1)(\forall C_2\in Y_2) : \{C_1,C_2\}\in \mathcal{E}_{\Pi_{1}}\}\\    
    &=\{\{Y_1,Y_2\}\subseteq_m \Sigma_{\Pi_{1.5}}\mid (\forall C_1\in Y_1)(\forall C_2\in Y_2)(\exists s_1\in C_1)(\exists s_2\in C_2): s_1\cap s_2=\emptyset\},\\
    \mathcal{N}_{\Pi_{1.5}}&=\{\{Y_1,\dots,Y_\Delta\}\subseteq_m \Sigma_{\Pi_{1.5}}\mid (\exists C_1\in Y_1,\dots,C_\Delta\in Y_\Delta):\{C_1,\dots,C_\Delta\}\in \mathcal{N}_{\Pi_{1}} \}\\
    &=\{\{Y_1,\dots,Y_\Delta\}\subseteq_m \Sigma_{\Pi_{1.5}}\mid (\exists C_1\in Y_1,\dots,C_\Delta\in Y_\Delta)
(\forall s_1\in C_1,\dots,s_\Delta\in C_\Delta):\\
&\quad\overset{\Delta}{\underset{i=1}{\cap}}s_i\neq\emptyset\}. 
\end{align*}
With this we prove the first part of the lemma.

Now, consider the class of $\Delta$-regular input graphs with a $m'$-coloring. Recall that $t$-round solvability of $\Pi$ is equivalent to $(t-0.5)$-round solvability of $\mathcal{R}(\Pi)$.
Therefore, the $0.5$-round solvability of $\Pi_{1.5}$ is equivalent to the $1$-round solvability of $\Pi_{1}$. However, the $1$-round solvability of $\Pi_1$ is equivalent to $2$-round solvability of $\Pi_0$. Therefore, it follows that $0.5$-round solvability of $\Pi_{1.5}$ is equivalent to two-round solvability of $\Pi_{0}$ which is the $(\Delta+1)$-coloring problem on the class of $m'$-colored $\Delta$-regular input graphs. This completes the proof.
\end{proof}

\end{document}